\documentclass[10pt,amsmath,amssymb,
               aps,
               prl,
               twocolumn,
               superscriptaddress,
               showpacs,
               floatfix,
               longbibliography,
               nofootinbib,
               preprintnumbers
]{revtex4-2}

\usepackage[utf8]{inputenc}
\usepackage[english]{babel}
\usepackage{color}
\usepackage{graphicx}
\usepackage{tabularx}
\usepackage{dcolumn}
\usepackage{microtype}
\usepackage[hyperindex=true,colorlinks=true]{hyperref}
\hypersetup{citecolor=[rgb]{0.125,0.679,0.196}} 

\usepackage{algorithm,algpseudocode,amssymb,amsthm,amsmath,amstext,amsbsy,amsopn}
\usepackage{braket}
\usepackage{bm}
\usepackage{MnSymbol}
\usepackage{slashed}

\def\orcid#1{\href{https://orcid.org/#1}{\!\includegraphics[keepaspectratio,width=0.7em]{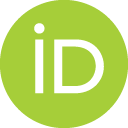}}}

\begin{document}

\title{Accelerating Neural Quantum States learning with Hamiltonian geometry}

 \author{M.~Drissi$^*$ \orcid{0000-0001-9472-6280}}
     \email[]{mehdi.drissi@tu-darmstadt.de}
     \affiliation{Technische Universität Darmstadt, Department of Physics, 64289 Darmstadt, Germany}
     \affiliation{ExtreMe Matter Institute EMMI, GSI Helmholtzzentrum für Schwerionenforschung GmbH, 64291 Darmstadt, Germany}

 \author{J.~Rozal\'en~Sarmiento$^*$ \orcid{0000-0002-0660-1216}}
     \email[]{javi.rozalen@fqa.ub.edu}
     \affiliation{Departament de Física Quàntica i Astrofísica, Universitat de Barcelona (UB),
     Martí i Franquès 1, E08028 Barcelona, Spain}
     \affiliation{Institut de Ciències del Cosmos, Universitat de Barcelona (UB),
     Martí i Franquès 1, E08028 Barcelona, Spain}

 \author{A.~Rios \orcid{0000-0002-8759-320}}
     \affiliation{Departament de Física Quàntica i Astrofísica, Universitat de Barcelona (UB),
     Martí i Franquès 1, E08028 Barcelona, Spain}
    \affiliation{Institut de Ciències del Cosmos, Universitat de Barcelona (UB),
     Martí i Franquès 1, E08028 Barcelona, Spain}

\date{\today}

\begin{abstract}
    
    Neural Quantum States have achieved state-of-the-art accuracy in solving quantum many-body problems.
    To accelerate calculations, optimization algorithms are undergoing renewed scrutiny.
    In this work, we design a novel geometry capturing the global shape of the energy landscape
    to guide the optimization process.
    We demonstrate the versatility of 
    the resulting Decisional Gradient Descent
    on discrete spin lattices and continuous nuclear systems,
    finding more robust and faster convergence than Stochastic Reconfiguration,
    with up to an order of magnitude fewer iterations for atomic nuclei.
    This demonstrates its potential to accelerate Neural Quantum States in realistic physics applications.

\end{abstract}

\maketitle

\paragraph{Introduction.}

Solving the quantum many-body problem is one of the major challenges of
modern physics~\cite{AndersonMore1972,KadanoffBaymBook,Blaizot1986,Mahan1990,Dickhoff_book}.
Connecting the fundamental interactions between particles to
emergent collective properties of matter
remains a daunting task despite the substantial growth of computational
power over the past decades~\cite{vanLeeuwen_book,Martin2016}.
Atomic nuclei are iconic in this respect. Their structure stemming from the strong force
still remains to be fully elucidated \emph{ab initio} despite the discovery of
their elementary constituents a century ago~\cite{Bogner_review_2010,Hergert_review_2020,Lovato_review_2027}.
Accurate predictions of nuclear properties
have direct consequences for various fields of physics,
from the search of new physics beyond the standard model,
via the precise measurement of
$\beta$-decay processes~\cite{agostinitoward2023,gorchteinsuperallowed2024,hardysuperallowed2020},
all the way to our understanding of nucleosynthesis and
its key astrophysical sites such as core-collapse supernovae and neutron-star mergers~\cite{jostfinite2026,huthconstraining2022,arcones2023origin}.
Similar challenges are faced in the fields of quantum chemistry~\cite{hermann_review_2023} and condensed matter~\cite{randeria_review_2014},
where predictions of molecular properties and phases of matter
ultimately require solving a quantum many-body problem. 

A wide range of strategies have been designed to address this challenge,
including mean-field theory with perturbative corrections~\cite{tichaimany2020,marino2026closed,tsukiyamainmedium2011,soma2020self}
and direct variational approaches~\cite{barrettabinitio2013,becca_sorella_2017}.
A promising new avenue is the development of
\emph{Neural Quantum States} (NQS) which aim at modeling accurately
complex many-body wave functions employing neural-network-based
ansätze~\cite{carleotroyer2017solving,Kim_unitary_2024,Lou_unitary_2024}. 
First introduced in the context of spin lattices~\cite{carleotroyer2017solving}, NQS have now
been successfully applied to a wide range of many-body systems,
including atoms~\cite{hermann_review_2023}, molecules~\cite{Pfau_2024},
Fermi gases~\cite{Pescia2024,Kim_unitary_2024,Lou_unitary_2024},
and atomic nuclei~\cite{Lovato_review_2027}.
Based on Variational Monte Carlo (VMC), the many-body problem is reformulated
as an optimization one where the expectation value of the Hamiltonian must be minimized.

NQS optimization problems span
a high-dimensional parameter space, with typically $10^4-10^5$ parameters,
and a highly non-linear loss function.
While this problem may be tackled with off-the-shelf machine learning (ML) optimizers, 
tailored algorithms for NQS generally provide faster
optimizations, thus allowing the exploration of more complex many-body systems~\cite{ChenEmpoweringDeepNeural2024a,RendeSimpleLinearAlgebra2024,carleotroyer2017solving,sorella1998green}. 
The gold standard in NQS optimization is based on a quantum extension of the Natural Gradient Descent
(NGD)~\cite{amari1998natural,Stokes2020}.
This so-called \emph{Stochastic Reconfiguration} (SR) optimizer
consists in adding a quadratic penalty term to the gradient descent~\cite{nocedal2006numerical}
dictated by the real part of the Quantum Geometric Tensor (QGT)~\cite{Stokes2020}.
By capturing part of the geometry of the optimization problem,
namely the fact that quantum states lie in a projected space, standard
gradient descent gets accelerated drastically~\cite{ChenEmpoweringDeepNeural2024a,RendeSimpleLinearAlgebra2024,becca_sorella_2017}. 

In spite of its great successes,
several \emph{ad hoc} adaptations are often necessary to tune SR and
get a stable convergence for the problem of interest.
These can sometimes slow down the optimization prohibitively,
as reported in some time-dependent or recurrent neural network
applications~\cite{schmitt2025simulating,lange2024neural}.
In those cases, the optimization usually falls back to 
slower, yet more robust algorithms, such as Adam~\cite{kingma2014adam}.
Designing an NQS optimization algorithm,
efficient and stable out of the box for a wide variety of Hamiltonians,
with only minor adjustments of hyperparameters,
remains an open problem to this day.

In this Letter, we take a decisive step towards the design of such a versatile algorithm
by introducing a novel geometry that captures
at the global level the shape of the energy landscape associated
with any Hamiltonian.
As a proof of principle, the adaptivity of the geometry is shown to accelerate
and stabilize the NQS optimization performance with respect to SR across discrete
and continuous many-body systems, spanning frustrated spin lattices
and strongly-interacting nucleons binding into atomic nuclei.
The resulting algorithm thereby extends the reach of NQS to more complex systems.

\paragraph{Hamiltonian geometry.}

For a given Hamiltonian $H$ and normalized NQS $\Psi_\theta$, the objective is to find a set of
parameters $\theta^* \in \mathbb{R}^D$ that minimizes the energy
$E(\theta) = \braket{\Psi_\theta | H | \Psi_\theta}$.
Assuming that the NQS is expressive enough,
we would obtain at the optimal point a good approximation to the exact ground-state wave function
$\Psi_{\theta^*} \simeq \Psi_{\mathrm{gs}}$ and energy
$E(\theta^*) \simeq E_{\mathrm{gs}}$.
To this end, most optimization algorithms undergo an iterative cycle.
At a given iteration $n$, local information is gathered on $E(\theta)$ around the current best estimate
$\theta_n$, such as the gradient $\nabla E(\theta_n)$, and this information is used to update
the parameters as $\theta_{n+1} = \theta_n + \delta_n$.
Starting from an initial guess $\theta_0$, the goal is to converge to
the energy minimum at the smallest computational cost possible. 

In this Letter, we consider the class of optimizers where $\delta_n$
is obtained by solving local optimization problems
\begin{equation*}
    \delta_n = \mathrm{argmin}_{\delta \in \mathbb{R}^D}
        \left\{
            \ E(\theta_n) + \nabla E(\theta_n)^T \, \delta + P_n(\Psi_{\theta_n+\delta}) \  
        \right\} \ ,
\end{equation*}
where $P_n(\Psi_{\theta_n+\delta})$ are penalty functions that represent our \emph{a priori} knowledge
at the $n^{\mathrm{th}}$ iteration of where we expect the optimal parameter set $\theta^*$ to lie.
As an example, the standard gradient descent optimizer
is obtained for a penalty proportional to the squared Euclidean norm $P_n \propto \lVert \delta \rVert^2$.
This agnostic choice treats as equally plausible all directions in the parameter space.
Our goal is to explore and motivate what could be the best choice for $P_n(\Psi_{\theta_n+\delta})$.
To guide our choice, we use three criteria:
\begin{itemize}
    \item[(i)] for numerical efficiency, we want the computational cost of $\delta_n$
                 to be as low as possible,
    \item[(ii)] for fast convergence, we require a penalty function that depends on $\delta$
                as $P_n(\Psi_{\theta_n+\delta}) \simeq E(\theta_n + \delta)$,
    \item[(iii)] for stability, we demand the local optimization problem to have a unique
                 bounded solution $\delta_n$.
\end{itemize}

Motivated by criterion (i), we restrict our choice to
penalty functions that can be expressed as a statistical average
employing the same Monte Carlo samples already generated to evaluate
$E(\theta_n)$ and $\nabla E(\theta_n)$ in VMC. 
These samples $X$ are distributed according to the Born probability distribution
$p_{\theta_n}(X) = \lvert\braket{ X | \Psi_{\theta_n}}\rvert^2$.
Under this assumption, we consider only penalty terms that can be expressed as
$P_n(\Psi_{\theta_n+\delta}) = D_S(p_{\theta_n}, p_{\theta_n+\delta})$ where
\begin{equation*}
    D_S(p_{\theta_n}, p_{\theta_n + \delta})
              = \mathbb{E}_{p_{\theta_n}}[S(X, p_{\theta_n + \delta})]
                -
                \mathbb{E}_{p_{\theta_n}}[S(X, p_{\theta_n})]
\end{equation*}
with $S(X,p)$ a general real-valued function representing
the penalty score we associate to a given sample $X$ and probability distribution $p$.
The second, $\delta$-independent term is subtracted to fix $P_n(\Psi_{\theta_n}) = 0$ for convenience. 
The space of possible penalty terms of this form has been studied extensively
in the statistics literature~\cite{waghmare2026proper,dawid2014theory,gneiting2007strictly}.
Proper scoring rules $S$, which define via their divergence $D_S$
a so-called \emph{decision geometry} on the manifold of probability distributions,
have been systematically characterized~\cite{dawid2012proper,ehm2012local,parry2012proper}.
By providing freedom in the choice of $S$, it generalizes the information geometry
based on the Kullback-Leibler (KL) divergence $D_{\mathrm{KL}}$ and used by
NGD~\cite{amari2016information,dawid2007geometry}.
which goes beyond the standard information geometry

Based on the classifications developed in decision geometry theory,
we have scanned the class of relevant scoring rules according to criteria (i)-(iii).
As discussed in the End Matter, we find a unique score $S$ and divergence $D_S$ satisfying these constraints.
The resulting divergence is a \emph{separable Bregman divergence}~\cite{grunwald2004game,bregman1967relaxation}
due to its quasi-local nature in the samples. This approach generalizes NGD to 
ML problems defined by loss functions without explicit training data available.
We dub the corresponding optimizer \emph{Decisional Gradient Descent} (DGD).
Explicit expressions for $S$ and $D_S$ are given in the End Matter for such loss functions.
However, by working on the space of classical probabilities rather than quantum wave functions,
the resulting penalty term lacks precise information on the phase.

To incorporate the relevant phase information in the optimization process, we extend the space of
divergences to separable Bregman divergences
defined directly on wave functions, i.e.\ we consider
\begin{equation*}
    D_\Phi(\Psi_\theta, \Psi_{\theta+\delta})
    \! = \! \Phi(\Psi_\theta) - \Phi(\Psi_{\theta+\delta})
      - \mathrm{d}\Phi(\Psi_{\theta+\delta}) (\Psi_\theta -  \Psi_{\theta+\delta}) \ ,
\end{equation*}
where $\Phi$ is a general convex function defined on the space of square integrable functions.
Again, we find that there is essentially only one $\Phi$ that satisfies
criteria (i)-(iii), i.e.\
\begin{align*}
    \Phi_H(\Psi_\theta) \! &= \! \braket{\Psi_\theta | H - E_{\mathrm{min}} | \Psi_\theta} \ , \\
    D_H(\Psi_\theta, \Psi_{\theta+\delta})
    \! &= \! E(\theta+\delta) -
    2\mathrm{Re}\braket{\Psi_\theta | H \! - \! E_{\mathrm{min}} | \Psi_{\theta+\delta}} \\
        &\phantom{= \!} +  E(\theta)  - 2\, E_{\mathrm{min}} .
\end{align*}
$E_\mathrm{min}$ is a real hyperparameter that must be lower than the ground-state energy,
i.e.\ $E_\mathrm{min} \leq E_{\mathrm{gs}}$, to ensure the convexity of $\Phi$.
We refer to the geometry defined by $D_H$ as \emph{Hamiltonian geometry}
and will keep referring to its corresponding optimizer as DGD.
The construction of $\Phi_H$ and $D_H$ is further detailed in the End Matter.

\begin{figure*}
    \includegraphics[width=\linewidth]{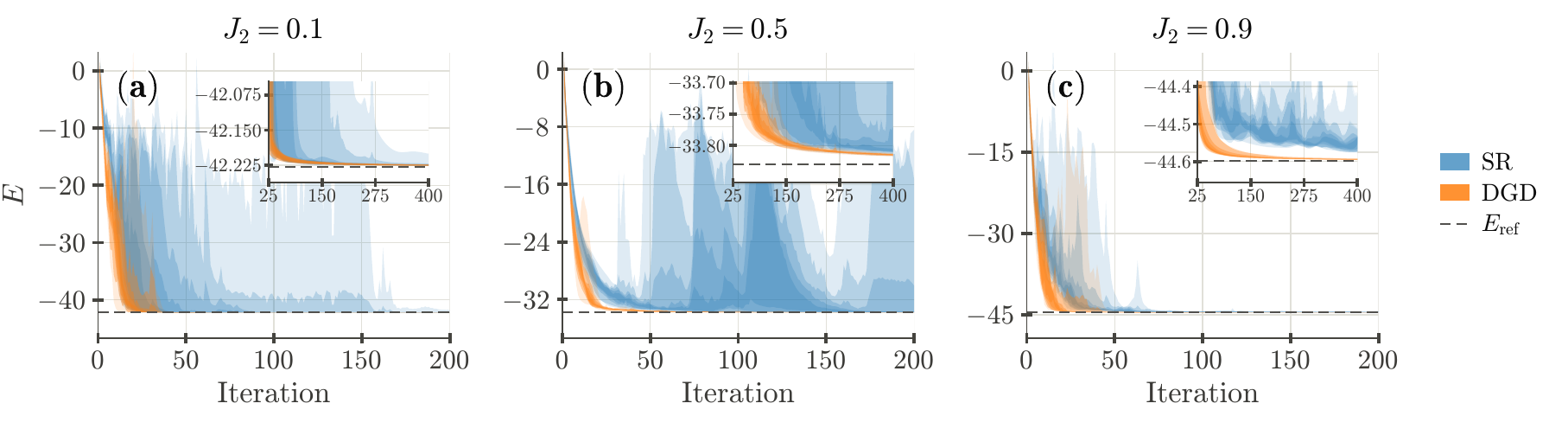}
    \caption{Energy minimizations for $J_2=0.1$ (a), $J_2=0.5$ (b), and $J_2=0.9$ (c), for DGD (orange) and SR (blue). We pick optimal settings for each system.
    For clarity, $10$ optimization runs are shown as a linear opacity gradient with its innermost region being the most opaque.
    The dashed line is the minimum energy $E_\text{ref}$ obtained across all runs (see Supplemental Material).
    }
    \label{fig:dgd-vs-sr-spins}
\end{figure*}

With this choice, the penalty satisfies criterion (ii).
Additionally, the convexity of $\Phi$ ensures that $D_H \geq 0$
and that its second-order Taylor expansion reads
\begin{equation*}
    D_H(\Psi_\theta, \Psi_{\theta+\delta})
        = \frac{1}{2} \delta^T M_H(\theta) \ \delta  + O(\lVert\delta\rVert^3)\ ,
\end{equation*}
with $M_H(\theta) \succeq 0$ the associated symmetric and
positive semi-definite metric. These properties guarantee that
there is a finite solution $\delta$ to the approximation
of the local optimization problems, thereby ensuring some minimal stability
in the parameter update and contributing to fulfilling criterion (iii).
For normalized wave functions, the local metric that we  use in practice reads
\begin{equation*}
    M_H(\theta)_{ij}=2\mathrm{Re}\braket{\partial_{\theta_i}\Psi_\theta\vert H - E_\mathrm{min}\vert\partial_{\theta_j}\Psi_\theta} \, .
\end{equation*}
Working with the quadratic approximation of $D_H$
ensures that the numerical cost of each step remains similar to SR
and satisfies criterion (i). At the same time,
$M_H(\theta)_{ij} \simeq \partial_{\theta_i} \partial_{\theta_j} E(\theta)$
in the Generalized Gauss-Newton (GGN) approximation where
$\partial_{\theta_i} \partial_{\theta_j} \Psi_\theta \simeq 0$,
thereby ensuring that criterion (ii) remains satisfied locally.
This is akin to the quasi-Newton interpretation of NGD for supervised
learning problems~\cite{martens2020new}.
More details on the geometric interpretation of $M_H$
are given in the End Matter.

\paragraph{Numerical experiments.}

To test the efficiency of Hamiltonian geometry in guiding the optimization process,
we have performed several numerical experiments comparing DGD to SR
in terms of speed and stability with similar implementations. 
We now specify the hyperparameters chosen for SR and DGD.
Regarding DGD, we note that in the limit $E_{\mathrm{min}} \to -\infty$
DGD recovers SR, i.e.\
$M_H(\theta) \sim  -E_\mathrm{min} M_\mathrm{SR}(\theta)$
with the SR metric 
\begin{align*}
    M_\mathrm{SR}(\theta)_{ij} = 2 \mathrm{Re}
        \braket{
            \partial_{\theta_i} \! \Psi_\theta
            |
            \partial_{\theta_j} \! \Psi_\theta
        }
\end{align*}
given by the QGT. 
In this limit, the geometry becomes independent of the Hamiltonian and the penalty no longer
approaches $E(\theta+\delta)$. For this reason, we estimate that $E_{\mathrm{min}}$
should be taken \emph{a priori} as close as possible to $E_{\mathrm{gs}}$, or a tight known lower bound,
and re-parametrize it according to $\varepsilon = E_{\mathrm{gs}} - E_{\mathrm{min}}>0$ to be
taken as small as possible.
In addition, to ensure that the approximation of $D_H$ by its local metric $M_H$ remains
valid, we add a regularization term $\frac{1}{2} \lambda \delta^T \delta$ to constrain
the maximum size of $\lVert\delta\rVert$.
Regarding SR, we follow the literature and add the same regularization term
and a learning rate $\eta$~\cite{becca_sorella_2017}.
In both cases, $\delta$ is obtained by solving a linear system,
\begin{align*}
    \delta^{\mathrm{DGD}} &= - \left(M_H(\theta) + \lambda\right)^{-1}\nabla E(\theta) \ , 
    \\
    \delta^{\mathrm{SR}}  &= - \eta\left(M_{\mathrm{SR}}(\theta) + \lambda\right)^{-1}\nabla E(\theta) \ .
\end{align*}

To mitigate potential selection biases and provide
a global comparison between optimizers, we explore a grid of hyperparameters and
select automatically the best-performing settings. 
For SR and DGD, the settings are $s=\left( \eta, \lambda\right)$
and $s=\left(\varepsilon,\lambda\right)$, respectively.
For each setting $s$, $10$ runs are performed with different random initialization seeds.
A quality score $\mathcal Q$, based on the number of runs converged near the minimum energy,
and a speed score $\mathcal S$, based on the number of iterations it takes to converge an ansatz, are combined
into a global performance score as $\mathcal P_w(s) = w\mathcal Q(s) + (1 - w)\mathcal S(s)$, with
$w,\mathcal Q,\mathcal S\in[0,1]$. 
In this Letter, results are displayed for $w=0.5$.
We stress that the exploration is performed independently for each optimizer and physical system,
thereby allowing tuning of the hyperparameters.
More details on the automatic selection of the best performing settings,
and numerical results for the whole hyperparameter grid, are given
in the Supplemental Material.

\begin{figure*}
    \includegraphics[width=\linewidth]{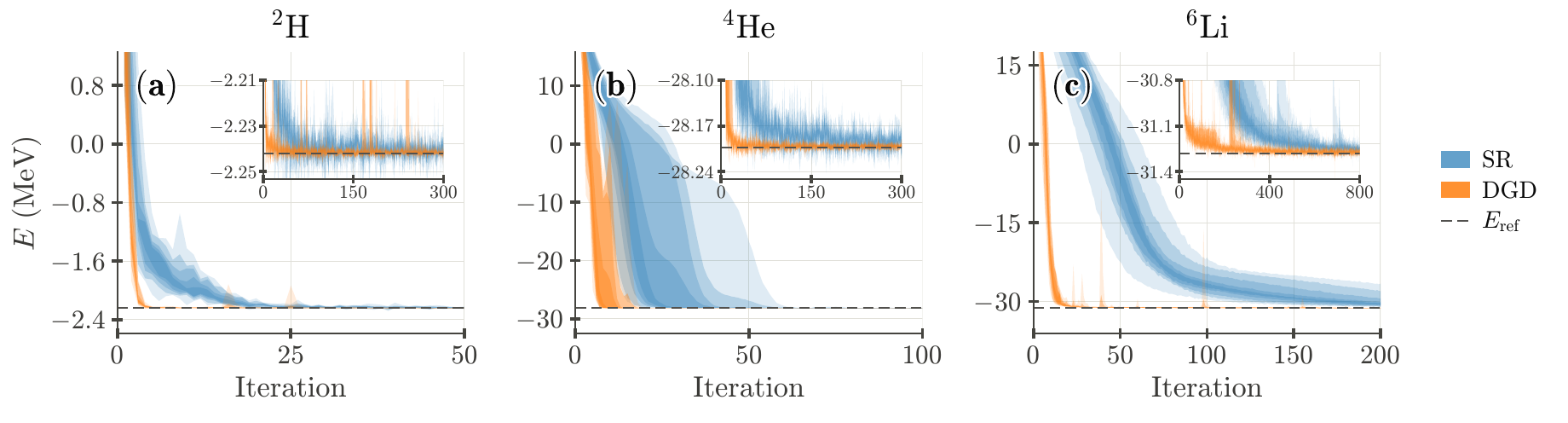}
    \caption{Same as Fig.~\ref{fig:dgd-vs-sr-spins} for nuclei.
    Energy minimizations for $^2\text{H}$, $^4\text{He}$, and $^6\text{Li}$ are shown in panels (a), (b), and (c), respectively.}
    \label{fig:dgd-vs-sr-nuclei}
\end{figure*}

\begin{table}[t]
\caption{{\label{tab:best-settings-spins}}
Median $\bar E$ and dispersion $\Delta \bar E$ of final energy and number of iterations to convergence $\bar N$
for the $J_1$--$J_2$ model.}
\begin{ruledtabular}
\begin{tabular}{lcccc}
$J_2$ & $\bar E_\mathrm{SR}$ & $\bar E_\mathrm{DGD}$ & $\bar N_\mathrm{SR}$ & $\bar N_\mathrm{DGD}$ \\
\hline\noalign{\vskip 1pt}
$0.1$ & $-42.224(9)$ & $-42.225(1)$ & $37^{+40}_{-9}$ & $28^{+3}_{-6}$ \\
$0.3$ & $-37.31(1)$ & $-37.307(1)$ & $50^{+20}_{-20}$ & $27^{+5}_{-4}$ \\
$0.5$ & $-33.808(5)$ & $-33.813(2)$ & $137^{+70}_{-20}$ & $82^{+20}_{-10}$ \\
$0.7$ & $-36.03(2)$ & $-36.07(3)$ & $206^{+30}_{-90}$ & $150^{+100}_{-60}$ \\
$0.9$ & $-44.56(2)$ & $-44.594(2)$ & $116^{+50}_{-30}$ & $35^{+6}_{-6}$ \\
\end{tabular}
\end{ruledtabular}
\end{table}

The first tests are run for a $4 \times 4$ square lattice of spins interacting through a 
$J_1$--$J_2$ Hamiltonian~\cite{wu2024variational,Qian2024}.
For this benchmark of a frustrated system, we use the state-of-the-art
Vision Transformer of Ref.~\cite{viteretti2023transformer}
with $\sim 6$k
parameters over a computational basis of many-body spin states, $\ket{\sigma}$, spanning $12{,}870$
configurations with  magnetization $S_z=0$.
The energy, gradient and metric are evaluated exactly by summing over these configurations, thereby ensuring
that differences stem uniquely from the optimization strategy
and not from basis truncations or statistical sampling.
To span a wide range of phenomenology and different many-body correlations,
we consider the couplings $J_2\in\{0.1, 0.3, 0.5, 0.7, 0.9\}$ for $J_1=1$.

Numerical results are displayed in Fig.~\ref{fig:dgd-vs-sr-spins} for a representative subset of $J_2$
values.
We show $10$ minimization runs for each optimizer and compare these to a reference energy, $E_\text{ref}$.
This reference is computed as the minimum energy obtained across all settings and optimizers;
see Supplemental Material for more details.
We run the optimizers for a fixed number of $N_\text{iter}$ iterations.
For clarity, the main figures show results up to a reduced number of iterations,
while the insets show results up to the final iteration.
First, we note that DGD always converges at least as fast as SR during the first tens of iterations.
Critically, DGD converges much faster than SR
as it approaches the reference energy. 
Instead, SR often converges more slowly close to the minimum and struggles
to reach the same level of final accuracy as DGD.

These results are complemented in Table~\ref{tab:best-settings-spins},
where we quantify the performances of DGD and SR in terms of two metrics.
First, the median of the final energies, $\bar{E}$, computed
over the converged runs, and its dispersion, $\Delta\bar{E}$,
obtained from the standard deviation of the final energies for the same runs.
Second, the number of iterations necessary to reach convergence, $\bar{N}$.
The dispersion on $\bar{N}$ is given by its first and third quartiles. 
Overall, DGD finds more accurately the energy minimum as indicated by its $\bar{E}$ and $\Delta\bar{E}$ values.
It does so with fewer iterations on average, irrespective of the $J_2$ value,
as reflected in the reduced $\bar{N}$ values for DGD in Table~\ref{tab:best-settings-spins}.
In most cases, the reduction is close to a factor of $2$ compared to SR,
and up to a factor of $3$ for $J_2=0.9$.
We stress that this happens across values of $J_2$ for which several phases have been predicted
to exist~\cite{Qian2024,Sinibaldi2025}.

Moreover, as seen in Fig.~\ref{fig:dgd-vs-sr-spins} and in the reduced $\bar N$ dispersion in Table~\ref{tab:best-settings-spins}, DGD is more robust against fluctuations. In SR, despite choosing optimal settings, we find that the energy can strongly fluctuate depending on the initial seed. 
This happens because the settings that are automatically picked correspond to SR hyperparameters
which are on the verge of stability to compete against the convergence speed of DGD. 
Complementarily, we provide detailed numerical results for various hyperparameters
in the Supplemental Material. These show that a small deviation from these optimal settings results in either
unstable convergence or loss of speed for SR.
The performances of DGD are less sensitive to the choice of hyperparameters, except for
ensuring a minimal $\lambda$-value.
This analysis indicates that Hamiltonian geometry can be used to efficiently optimize
NQS for spin systems across different phases. 
This confirms our preliminary results
with this metric on the Ising and $J_1$--$J_2$ models~\cite{sarmiento2025decisional}
and the results obtained
in Refs.~\cite{zhang2026projected,kliczkowski2026augmented} on spin systems.

We now test the performance of DGD on atomic nuclei
described by pionless effective field theory
at leading order~\cite{schiavilla2023pionless}. 
This interaction, including a three-body term, has been shown to successfully
capture the evolution of nuclear structure
with mass number up to $A=58$ in previous NQS simulations~\cite{fore2026mediummassnucleineuralquantum}.
We  use an adapted version of the Pfaffian-Jastrow ansatz of Ref.~\cite{fore2026mediummassnucleineuralquantum},
with $\sim12$k parameters, defined over a single-particle basis $\ket{x}=\ket{\vec{r},s,t}$,
with $\vec{r}$, $s$ and $t$ the space, spin and isospin coordinates of a nucleon.
Note that this basis combines continuous and discrete degrees of freedom.
Here, calculations of the energy, gradient, and metric are performed with $16$k Monte Carlo samples,
thus testing DGD in realistic VMC settings.

\begin{table}
\caption{\label{tab:best-settings-nuclear} Same as Table~\ref{tab:best-settings-spins}
for nuclei. Wall time to convergence ratios are also displayed.}
\begin{ruledtabular}
\begin{tabular}{lccccc}
Nucleus & $\bar E_\mathrm{SR}$ (MeV) & $\bar E_\mathrm{DGD}$ (MeV)& $\bar N_\mathrm{SR}$ & $\bar N_\mathrm{DGD}$ & $t_\mathrm{DGD} / t_\mathrm{SR}$ \\
\hline\noalign{\vskip 1pt}
$^{2}\mathrm{H}$ & $-2.241(4)$ & $-2.242(1)$ & $19^{+3}_{-1}$ & $3^{+1}_{-0}$ & $0.29$ \\
$^{3}\mathrm{H}$ & $-8.473(8)$ & $-8.475(3)$ & $119^{+40}_{-30}$ & $6^{+0}_{-1}$ & $0.10$ \\
$^{4}\mathrm{He}$ & $-28.19(1)$ & $-28.201(5)$ & $46^{+10}_{-10}$ & $8^{+4}_{-0}$ & $0.72$ \\
$^{6}\mathrm{Li}$ & $-31.25(2)$ & $-31.27(2)$ & $391^{+10}_{-30}$ & $37^{+100}_{-3}$ & $0.36$ \\
\end{tabular}
\end{ruledtabular}
\end{table}

We provide results for the few-body isotopes $^{2}\text{H}$, $^{3}\text{H}$, $^{4}\text{He}$, and $^{6}\text{Li}$. 
The panels (insets) of Fig.~\ref{fig:dgd-vs-sr-nuclei} show the first $50$ ($300$), $100$ ($300$) and $200$ ($800$) iterations of energy convergence for $^2$H, $^4$He and $^6$Li using DGD and SR with optimal settings. 
As in spin systems, DGD clearly outperforms SR in all the cases considered,
both in terms of speed and final precision. 
Again, we identify a consistent acceleration pattern,
particularly noticeable when approaching the energy minimum.
In Table~\ref{tab:best-settings-nuclear} we report similar quantitative metrics
as in Table~\ref{tab:best-settings-spins}.
The energy dispersion $\Delta \bar E$ now sums in quadrature Monte Carlo sampling uncertainty
with initial-seed fluctuations.
As for spin systems, we note that these remain smaller for DGD compared to SR.
While the energy minima are of comparable quality for both optimizers,
DGD reaches them with far fewer iterations, reducing them by a factor between $5$ and $20$.
Compared to spin systems, the speed-up with DGD is more pronounced for nuclear systems.
This could reflect a more important contribution of the Hamiltonian
in the complexity of the energy optimization problem.
Last, we report the overall gain in wall time using DGD over SR
in an additional column of Table~\ref{tab:best-settings-nuclear}.
While these values are implementation and hardware dependent,
our results indicate that in all cases DGD is at least $20 \%$ faster than SR.
A full analysis of these trends lies beyond the scope of this Letter,
but the results demonstrate the capabilities of DGD in practical physics cases.
Further details on the algorithms and hardware used in these numerical experiments are given in the End Matter and Supplemental Material.

\paragraph{Conclusion.}
In this Letter we introduced the novel Hamiltonian geometry and demonstrated how
DGD, an optimizer based on it, reliably accelerates and stabilizes the optimization of NQS
for frustrated spin systems and atomic nuclei. Crucially, the gain observed using DGD over SR
is more pronounced in the realistic nuclear systems where the energy landscape is more complex.
This demonstrates the promising capabilities of optimizers based on Hamiltonian geometry
to tackle heavier nuclei and other complex systems such as molecules using NQS tailored to quantum chemistry.

\begin{acknowledgments}
We thankfully acknowledge helpful discussions with James Keeble and Jane Kim,
as well as Achim Schwenk for providing feedback on an earlier version of the manuscript.
This work has been financially supported by MCIN/AEI/10.13039/501100011033
from the grants PID2023-147112NB-C22 and CEX2024-001451-M
to the “Unit of Excellence María de Maeztu 2025-2031” award to the Institute of Cosmos Sciences. 
Additional support is provided by the Generalitat de Catalunya (AGAUR) through grant 2025 SGR 00478. 
The work of M.D.~is supported by the Deutsche Forschungsgemeinschaft
(DFG, German Research Foundation) – Project-ID 279384907 – SFB 1245.
This research was also supported in part by grant NSF PHY-2309135
to the Kavli Institute for Theoretical Physics (KITP) via its workshop program.
The work of J.R.S. is supported by the predoctoral program AGAUR-FI ajuts (2024 FI-1 00824) Joan Oró de la Secretaria d'Universitats i Recerca del Departament de Recerca i Universitats de la Generalitat de Catalunya i del Fons Europeu Social Plus.
We acknowledge the computer resources at Artemisa and the technical support provided
by the Instituto de Fisica Corpuscular, IFIC(CSIC-UV).
Artemisa is co-funded by the European Union through the 2014-2020 ERDF Operative Programme of Comunitat Valenciana,
project IDIFEDER/2018/048. We also acknowledge RES resources provided by BSC in MareNostrum5 to FI-2026-1-0045.

$^*$These authors contributed equally to this work.

\end{acknowledgments}

\bibliography{biblio}

\clearpage

\section*{End Matter}

\subsection*{Implicit machine learning problems}
We consider the problem of finding a neural network model $p_\theta$
minimizing a loss $L(\theta) = \mathbb{E}_{X\sim p_\theta}\left[ l(X,p_\theta) \right]$
whose minimum implicitly defines a target distribution $q$.
This setting is typical of ML problems
where too few samples of $q$ are available.
In this section, we build a scoring rule
$S(X,p_\theta)$ and its divergence $D_S(p_\theta, p_{\theta+\delta})$
which satisfy criteria (i)-(iii) for a generic loss $L(\theta)$.
For simplicity, we restrict the discussion to the case where $l(X,p_\theta) = l(X)$.

First, because we start from the current best guess $\theta$,
we require that the penalty is minimal for the parameter update $\delta=0$.
This implies that locally $D_S(p_\theta, p_{\theta+\delta})$ can be approximated by a symmetric
positive definite metric $M_S(\theta)$, which guarantees local stability.
At the global level, the stability is further ensured by requiring that
for any probability distribution $p_\theta$~and~$p_{\theta'}$, $D_S(p_\theta,p_{\theta'}) \geq 0$.
These requirements are equivalent to restricting to the class of 
\emph{proper} scoring rules $S$~\cite{waghmare2026proper,dawid2014theory,gneiting2007strictly},
thereby ensuring that criteria (i) and (iii) are satisfied.

Second, in order to fulfill criterion (ii) while keeping the calculation of
$\delta$ inexpensive as per criterion (i), we consider the subset of \emph{local}
proper scoring rules~\cite{dawid2012proper,parry2012proper}. In this case, there exists a function $s_\mathrm{local}$
such that the scoring rule $S(X,p_\theta) = s_\mathrm{local}(X,p_\theta(X))$ depends only on the probability distribution $p_\theta$
through its value at sample $X$. Bernardo's
theorem~\cite{bernardo1979expected} states that there exists essentially
only one such local score, namely the log score
$S_\mathrm{log}(X,p_\theta) = - \alpha \ln p_{\theta}(X) + \beta(X)$ with $\alpha > 0$
and $\beta(X)$ a function of the sample only.
This leads to a divergence that is proportional to the KL divergence, $D_{\mathrm{KL}}(p_\theta,q)=\mathbb{E}_{X\sim p_\theta}\left[ \log \frac{ p_\theta (X) }{q(X)} \right]$, i.e.\ $D_{S_\mathrm{log}} = \alpha \times D_{KL}$.
While this uniqueness theorem further motivates the use of NGD for implicit ML problems,
enforcing a penalty term independent of the loss $L(\theta)$ does not provide
enough flexibility on the choice of $S$ to satisfy our criterion (ii).

For this reason, we extend our search to scores beyond the pure local case.
Classes of quasi-local proper scoring rules have been studied and characterized in
Refs.~\cite{parry2012proper,ehm2012local} for samples on the real line, and in Ref.~\cite{dawid2012proper}
for discrete sample spaces.
These inspired the first DGD calculations for NQS
describing trapped spinless fermions~\cite{drissi2024second}.
Here, we consider a minimal extension of locality where
\begin{equation*}
S(X,p_\theta) = s_\mathrm{local}(X,p_\theta(X)) + s_\mathrm{global}(p_\theta) \ .
\end{equation*}
The set of proper scoring rules satisfying this property corresponds to separable Bregman scores~\cite{grunwald2004game,bregman1967relaxation}.
In this case, the scoring rule $S$ can be expressed as
\begin{align*}
    s_\mathrm{local}(X,p(X)) &= -\varphi'(X,p(X)) \ , \\
    s_\mathrm{global}(p) &= - \sum_X \left[ \varphi(X,p(X)) - p(X) \varphi'(X,p(X)) \right] \ ,
\end{align*}
and its divergence $D_S(p_\theta, p_{\theta+\delta})$ as
\begin{align*}
   D_S(p_\theta, p_{\theta+\delta}) \! &= \! \Phi(p_\theta) \! - \! \Phi(p_{\theta+\delta})
    \! - \! \mathrm{d}\Phi(p_{\theta+\delta})(p_\theta - p_{\theta+\delta}) \ , 
\end{align*}
where $\Phi(p_\theta) = \sum_X  \varphi(X, p_\theta(X))$ is 
a separable local convex potential, $\varphi(X, \cdot)$ a convex function,
and $\varphi'$ denotes the derivative with respect to the second variable only.

Here we consider the simple case where $\varphi(X, p(X)) = f(X) g(p(X))$
with $f(X) \geq 0$ and $g$ convex. Assuming that $l_{\mathrm{min}}$ is a lower bound on $l(X)$,
we can take $f(X) = l(X) - l_{\mathrm{min}}$ and $g$ such that
$s_\mathrm{global}(p_\theta) = L(\theta) - l_{\mathrm{min}}$.
This is achieved for $g$ solution of the ODE $xy' - y=x$,
i.e.\ $g(p(X)) = p(X) \ln p(X) - p(X)$. In this case we obtain
\begin{align*}
    \! S(X,p_\theta) &= -(l(X) - l_{\mathrm{min}})\ln p_{\theta}(X)
        + (L(\theta) \! - \! l_{\mathrm{min}}) \ ,\\
    \! D_S(p_{\theta},p_{\theta+\delta}) &= L(\theta+\delta) - L(\theta) \\
        &\phantom{=}
        + \! \underset{X\sim p_\theta}{\mathbb{E}}
        \left[(l(X) - l_\mathrm{min}) \ln \left( \frac{p_\theta(X)}{p_{\theta+\delta}(X)} \right)\right] \ , \\
    \! M_S(\theta)_{ij}
    \! &= \!\! \underset{X\sim p_\theta}{\mathbb{E}}
        \left[(l(X) \! - \! l_\mathrm{min}) \partial_{\theta_i}\ln p_\theta(X)  \partial_{\theta_j} \ln p_\theta(X) \right] ,
\end{align*}
This newly built divergence can be interpreted as the loss difference
plus a weighted generalization of the KL divergence,
thereby fulfilling criterion (ii).

\begin{figure*}[t!]
    \includegraphics[width=0.75\linewidth, trim=0.4cm 1.7cm 0.4cm 1.63cm, clip]{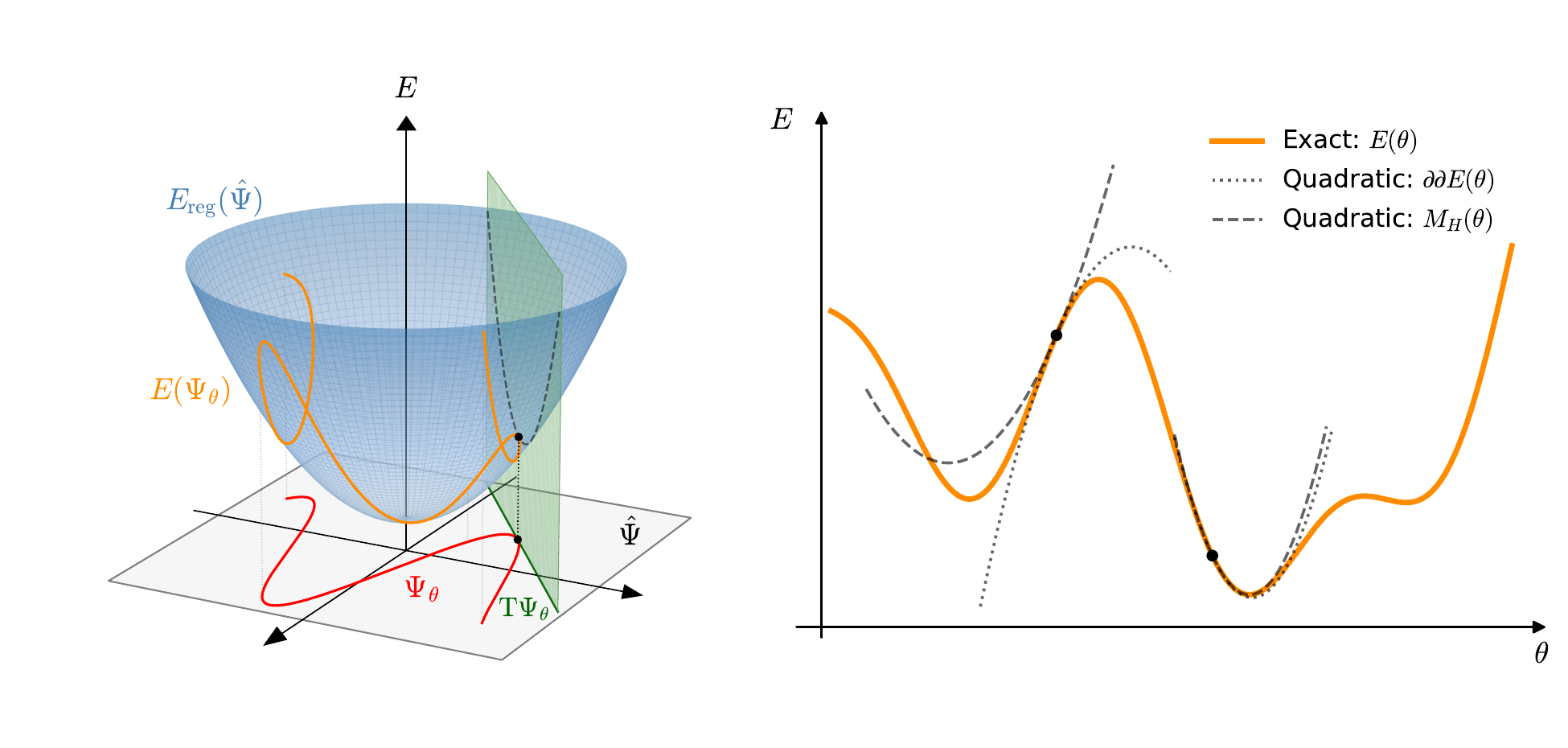}
    \caption{Left: Geometry of the local optimization problem.
             Right: Non-convex optimization problem and
             quadratic approximations of $E(\theta)$
             based on $\partial_{\theta_i}\partial_{\theta_j} E(\theta)$
             and $M_H(\theta)$. This illustrates how using $M_H(\theta)$ leads to a stable
             second-order optimizer.}
    \label{fig:geometric_interpretation}
\end{figure*}

\subsection*{Separable Bregman divergences on wave functions}
To apply the previous approach to NQS and the minimization of the energy $E(\theta)$,
one can simply represent the wave functions $\Psi_\theta$ as probability distributions
$p_{\theta}(N)$ over many-body eigenstates $\ket{N}$ fulfilling $H \ket{N} = E_N \ket{N}$ and use the eigenenergy $E_N$ as the local loss.
To account for the phase dependence of wave functions in the divergence,
we extend the space of separable Bregman divergences on probabilities to the one defined directly on
un-normalized wave functions $\hat{\Psi}$ and consider
\begin{align*}
    D_\Phi(\hat{\Psi}, \hat{\Psi}')
    \! &= \! \Phi(\hat{\Psi}) \! - \! \Phi(\hat{\Psi}')
      \! - \! \mathrm{d}\Phi(\hat{\Psi}') (\hat{\Psi} \! -  \! \hat{\Psi}') , \\
    \Phi(\hat{\Psi}) &= \sum_{N} \varphi(N,\hat{\Psi}(N)) \ .
\end{align*}
As in the classical case, we consider
$\varphi(N, \hat{\Psi}(N)) = f(E_N) g(\hat{\Psi}(N))$ with $f(E_N) \geq 0$ and a convex
function $g:\mathbb{C} \to \mathbb{R}$.
Here one can naturally take $f(E_N) = E_N - E_{\mathrm{min}}$ and $g(\hat{\Psi}(N)) = |\hat{\Psi}(N)|^2$
to ensure that the convex potential reads
$\Phi_H(\hat{\Psi}) = \braket{\hat{\Psi}| H \! - \! E_{\mathrm{min}}| \hat{\Psi}}$
and satisfies criterion (ii).
Eventually, we find
\begin{align*}
    D_H(\Psi_\theta, \Psi_{\theta+\delta})
        &=\! \sum_N (E_N - E_\mathrm{min}) |\Psi_{\theta}(N) -  \Psi_{\theta+\delta}(N)|^2 \\
        &=\! \braket{ \Psi_{\theta} \! - \! \Psi_{\theta+\delta} | H \! - \! E_\mathrm{min} | \Psi_{\theta} \! - \! \Psi_{\theta+\delta} } \\
        &= \! E(\theta+\delta) -
    2\mathrm{Re}\braket{\Psi_\theta | H \! - \! E_{\mathrm{min}} | \Psi_{\theta+\delta}} \\
        &\phantom{= \!} +  E(\theta)  - 2\, E_{\mathrm{min}} ,
\end{align*}
which defines the \emph{Hamiltonian geometry} over the manifold of normalized wave functions.

\subsection*{Local geometric interpretation}
Locally, the divergence $D_H(\Psi_\theta, \Psi_{\theta+\delta})$ defines a symmetric
positive semi-definite metric $M_H(\theta)$ which reads
\begin{equation*}
    M_H(\theta)_{ij} \! = \! 2 \mathrm{Re}
       \braket{
           \partial_{\theta_i} \! \Psi_\theta
           | H - E_{\mathrm{min}} |
           \partial_{\theta_j} \! \Psi_\theta
       } \ .
    \label{eq:dgd-metric-computational}
\end{equation*}
Reciprocally, one can show that the convex function $g(z)=|z|^2$ used to define
the global divergence $D_H$ is the only one leading to such local $M_H(\theta)$ metric.
This is particularly important because the model that is minimized at each iteration
using $M_H(\theta)$ reads
\begin{align*}
    \delta_n &= \mathrm{argmin}_{\delta \in \mathbb{R}^D}
        \left\{
            \, E(\theta_n)
            + \nabla E(\theta_n)^T \, \delta
            + \frac{1}{2} \delta^T M_H(\theta) \, \delta \,  
        \right\} \\
        &= 
        \mathrm{argmin}_{\delta \in \mathbb{R}^D}
        \left\{ E_{\mathrm{reg}}\left( \Psi_\theta + \nabla\Psi_{\theta}^T \, \delta \right) \right\} \ ,
\end{align*}
where $E_{\mathrm{reg}}$ is defined over the Hilbert space of un-normalized wave functions
$\hat{\Psi}$ as
\begin{equation*}
E_{\mathrm{reg}}( \hat{\Psi})
    = \braket{ \hat{\Psi} | H | \hat{\Psi}}
        - E_{\mathrm{min}} \left( \braket{\hat{\Psi} | \hat{\Psi}} - 1 \right)
\end{equation*}
and satisfies $E_{\mathrm{reg}}( \Psi_\theta) = E(\theta)$ for all $\theta$.

Therefore, the local optimization problem solved at each iteration
can be interpreted as the minimization of the regularized energy
$E_{\mathrm{reg}}$ within the tangent space $\mathrm{T}\Psi_\theta$
of the manifold of normalized wave functions $\Psi_\theta$, as illustrated
in Fig.~\ref{fig:geometric_interpretation}.
This amounts to neglecting
the curvature of the manifold $\Psi_\theta$ stemming from the fact that $\Psi_\theta$ lies
on the projected space of normalized states and from the particular ansatz itself.
In practice, this corresponds to a GGN approximation
where the Hessian of the loss function
$\partial_{\theta_i}\partial_{\theta_j} E(\theta)$ is approximated assuming
$\partial_{\theta_i}\partial_{\theta_j} \Psi_\theta \simeq 0$.
For NQS, the energy loss is a quadratic hermitian form over the vector space of un-normalized wave functions,
so one is actually minimizing the \emph{full} loss under the assumption that
$\partial_{\theta_i}\partial_{\theta_j} \Psi_\theta \simeq 0$.
In practice, we illustrate in Fig.~\ref{fig:geometric_interpretation}
how the GGN approximation $M_H(\theta)$ provides a second-order model of the energy when close to a minimum
while maintaining stable updates in negative curvature regions.

\subsection*{Computational cost of DGD}
Overall, the main difference between SR and DGD stems from the different
matrix elements of the local metrics $M_\mathrm{SR}$ and $M_{H}$.
In the computational basis,
\begin{equation*}
    M_H(\theta)_{ij}
    \! = \! 2 \mathrm{Re}
        \sum_{X X'} \! \! \braket{ X | H - E_{\mathrm{min}} | X'}\partial_{\theta_i} \!\Psi^*_\theta(X) \partial_{\theta_j} \! \Psi_\theta(X') \ ,
\end{equation*}
so that estimating $M_H(\theta)$ requires summing over samples $X$ and $X'$, one more than for $M_\mathrm{SR}$.
This additional sum is limited to configurations $X'$ connected to
sampled configurations $X$ where $\braket{ X | H | X'}\neq 0$.
Hamiltonian matrix elements are already evaluated for the
local energy so they can be re-used for the metric at no extra cost.
The main extra cost may come from the partial derivatives of the NQS at the
connected samples $X'$ which increases the batch dimension during the backward pass.

Once the metric is computed, we evaluate the parameter update $\delta$
by solving a linear system with direct algorithms.
For $M_\mathrm{SR}$, we use its standard estimator which preserves
symmetry and positivity even with a finite number of samples, so that we can use a Cholesky decomposition.
For $M_{H}$, the simple estimator we use does not have such guarantees,
so we use an LU decomposition with partial pivoting. 
The cost to solve the linear system is thus roughly doubled with this approach.
Despite this extra cost per iteration,
DGD still improves over SR by picking a faster and more stable optimization path.

Finally, we focused here on demonstrating the improvements arising from Hamiltonian geometry
and its local metric $M_H$ on the quality of the parameter update $\delta$.
The exact algorithm to evaluate $\delta$ can be further improved with standard numerical techniques such as
dimensionality reduction using a Sherman-Morrison-Woodbury formula~\cite{ChenEmpoweringDeepNeural2024a}
and Krylov-based algorithms to solve the linear systems more efficiently.
More details on the computational cost and the impact on wall time
of our implementation are provided in the Supplemental Material.

\end{document}


\title{Supplemental Material for ``Accelerating Neural Quantum States learning with Hamiltonian geometry''}

 \author{M.~Drissi \orcid{0000-0001-9472-6280}}
     \email[]{mehdi.drissi@tu-darmstadt.de}
     \affiliation{Technische Universität Darmstadt, Department of Physics, 64289 Darmstadt, Germany}
     \affiliation{ExtreMe Matter Institute EMMI, GSI Helmholtzzentrum für Schwerionenforschung GmbH, 64291 Darmstadt, Germany}

 \author{J.~Rozal\'en~Sarmiento \orcid{0000-0002-0660-1216}}
     \email[]{javi.rozalen@fqa.ub.edu}
     \affiliation{Departament de Física Quàntica i Astrofísica, Universitat de Barcelona (UB),
     Martí i Franquès 1, E08028 Barcelona, Spain}
     \affiliation{Institut de Ciències del Cosmos, Universitat de Barcelona (UB),
     Martí i Franquès 1, E08028 Barcelona, Spain}

 \author{A.~Rios \orcid{0000-0002-8759-320}}
     \affiliation{Departament de Física Quàntica i Astrofísica, Universitat de Barcelona (UB),
     Martí i Franquès 1, E08028 Barcelona, Spain}
    \affiliation{Institut de Ciències del Cosmos, Universitat de Barcelona (UB),
     Martí i Franquès 1, E08028 Barcelona, Spain}
     
\maketitle

\section{Algorithms and performance}
\label{app:numerical-algorithms-and-performance}

\subsection{Numerical implementation}
\label{app:numerical-algorithms}
In this Letter, we have introduced the Decisional Gradient Descent (DGD), a new optimization algorithm
for Neural Quantum States (NQS) which captures the shape of the variations of the loss function $E(\theta)$
induced by the Hamiltonian and the ansatz.
This is based on the following separable Bregman divergence
\begin{align}
    D_H(\Psi_\theta, \Psi_{\theta'})
        &=\! \braket{ \Psi_{\theta} \! - \! \Psi_{\theta'} | H \! - \! E_\mathrm{min} | \Psi_{\theta} \! - \! \Psi_{\theta'} } \\
        &= \! E(\theta+\delta) -
    2\mathrm{Re}\braket{\Psi_\theta | H \! - \! E_{\mathrm{min}} | \Psi_{\theta+\delta}} \nonumber \\
        &\phantom{= \!} +  E(\theta)  - 2\, E_{\mathrm{min}} \ , \nonumber
\end{align}
which defines the \emph{Hamiltonian geometry} over the manifold of normalized wave functions $\Psi_\theta$.
Locally, the divergence $D_H$ is approximated by its Taylor expansion at second order which reads
\begin{align}
    D_H(\Psi_\theta, \Psi_{\theta+\delta})
        &= \frac{1}{2} \delta^T M_H(\theta) \ \delta  + O(\lVert\delta\rVert^3)\ , 
\end{align}
with the local metric
\begin{align}
    M_H(\theta)_{ij}
        &= 2 \mathrm{Re}
        \braket{
            \partial_{\theta_i} \Psi_\theta
            | H - E_{\mathrm{min}} |
            \partial_{\theta_j} \Psi_\theta
        } \ , \label{eq:dgd-metric}
\end{align}
where $E_\mathrm{min}$ is a hyperparameter taken smaller than the ground-state energy,
$E_\mathrm{min} \leq E_\mathrm{gs}$ and ensures that $M_H$ is symmetric positive semi-definite.
This metric is used to define a local quadratic model that is minimized at each iteration to obtain the update
$\delta_n=\theta_{n+1}-\theta_n$, namely
\begin{equation}
    \delta_n = \mathrm{argmin}
            \left\{
                E(\theta_n)
                + \nabla E(\theta_n)^T \delta
                + \frac{1}{2} \delta^T (M_H(\theta_n) + \lambda) \delta \,  
            \right\} .
\end{equation}
Here, a regulator term $\frac{1}{2}\lambda \delta^T\delta$ is introduced to ensure that the norm
of $\delta_n$ remains sufficiently small for the Taylor expansion of $D_H$ to hold.
At each iteration, the parameter update thus reads
\begin{equation}
\label{eq:param-update}
    \delta^{\mathrm{DGD}}_n=-\left(M_H(\theta_n)+\lambda \right)^{-1}\nabla E(\theta_n)\, .
\end{equation}
For its numerical implementation, it is useful to express Eq.~\eqref{eq:dgd-metric} in the computational basis
in terms of the derivatives of $\ln \hat{\Psi}_\theta (X)$, where
$\hat{\Psi}_\theta$ is the un-normalized output of the neural network ansatz.
For this, we employ the usual trick of subtracting the mean of the derivatives of
$\ln \hat{\Psi}_\theta (X)$ instead of dividing by the norm.
The final expression thus reads
\begin{align}
\label{eq:dgd-metric-computational}
    M_H(\theta)_{ij} &=
        2\text{Re}\,\mathbb E_{X\sim\vert\Psi_\theta\vert^2} \bigg[
            \sum_{X'} \braket{X\vert H - E_\text{min}\vert X'}
            \frac{\hat{\Psi}_\theta(X')}{\hat{\Psi}_\theta(X)} \nonumber \\
        &\phantom{=2\text{Re}\, \mathbb E_{X\sim\vert\Psi_\theta\vert^2} \sum_{X'}}
        \times O_i(X)^* O_j(X') \bigg] \, ,
\end{align}
where
\begin{equation}
    O_i(X)=\partial_{\theta_i}\ln\hat{\Psi}_\theta(X)-\mathbb E_{X\sim\vert\Psi_\theta\vert^2}\left[ \partial_{\theta_i}\ln\hat{\Psi}_\theta(X) \right] \, .
\end{equation}
The expectation values can be estimated with standard Markov Chain Monte Carlo techniques.

Alternatively, the state-of-the-art optimization algorithm for NQS applications is
Stochastic Reconfiguration (SR)~\cite{becca_sorella_2017}.
Typically, SR is derived by requesting that the parameter update
$\delta$ drives the state $\Psi_{\theta+\delta}$ to follow the trajectory in imaginary time of
$\Psi_{\theta}(\Delta \tau) = e^{-H \Delta \tau} \Psi_\theta / \sqrt{\braket{\Psi_\theta |e^{-2H \Delta \tau} | \Psi_\theta}}$.
For small enough $\Delta \tau$, projecting the evolved state
$\Psi_{\theta}(\Delta \tau)$ back onto the manifold of wave functions leads to the update
\begin{equation}
\label{eq:param-update-sr}
    \delta^{\mathrm{SR}}_n  = - \eta\left(M_{\mathrm{SR}}(\theta_n) + \lambda\right)^{-1}\nabla E(\theta_n) \ ,
\end{equation}
where the learning rate $\eta$ can be related to the infinitesimally small $\Delta \tau$,
and where the SR metric reads
\begin{equation}
    M_\mathrm{SR}(\theta)_{ij} = 2 \mathrm{Re}
        \braket{
            \partial_{\theta_i} \! \Psi_\theta
            |
            \partial_{\theta_j} \! \Psi_\theta
        } \, ,
\label{eq:sr-metric}
\end{equation}
and is closely related to the Quantum Geometric Tensor (QGT) of the NQS.
Note that we have added in Eq.~\eqref{eq:param-update-sr} the same regulator
term as in Eq.~\eqref{eq:param-update} ensuring that the norm of $\delta_n$ remains sufficiently small.
This metric can be estimated statistically through the expression
\begin{equation}
    M_\mathrm{SR}(\theta)_{ij} = 2 \mathrm{Re}
        \,\mathbb E_{X\sim\vert\Psi_\theta\vert^2} \bigg[
         O_i(X)^* O_j(X) \bigg] \, .
        \label{eq:sr-metric-computational}
\end{equation}

While the DGD metric of Eq.~\eqref{eq:dgd-metric} is symmetric,
the statistical estimate of Eq.~\eqref{eq:dgd-metric-computational} with a finite number of samples
might not be. When sampling the expectation value over $X$,
the terms in the sum for each sample $X$ are not individually invariant under the exchange $i\leftrightarrow j$.
The positive definiteness of the metric can be similarly spoiled.
For this reason, when solving the linear system of Eq.~\eqref{eq:param-update} under Monte Carlo estimation,
we use numerical solvers that do not require the matrix $M_H$ to be symmetric nor positive definite.
In our work, in order to rule out any iteration artifacts and test the relevance of Hamiltonian geometry
as precisely as possible, we use only dense matrix solvers.
More specifically, we use the LU decomposition with partial pivoting for DGD for atomic nuclei,
and the Cholesky decomposition for the spin systems where full summation is used.
The LU decomposition costs roughly twice as many flops as the Cholesky decomposition
and is more sensitive to floating point arithmetic precision~\cite{GolubMatrixComputations}.
In contrast, the SR metric of Eq.~\eqref{eq:sr-metric} and the associated statistical estimator
of Eq.~\eqref{eq:sr-metric-computational} are symmetric by construction.
In our implementation of SR we therefore take advantage of those symmetries and
use the Cholesky decomposition both for spin systems and nuclei.

\begin{figure*}
    \centering
    \includegraphics[width=\linewidth]{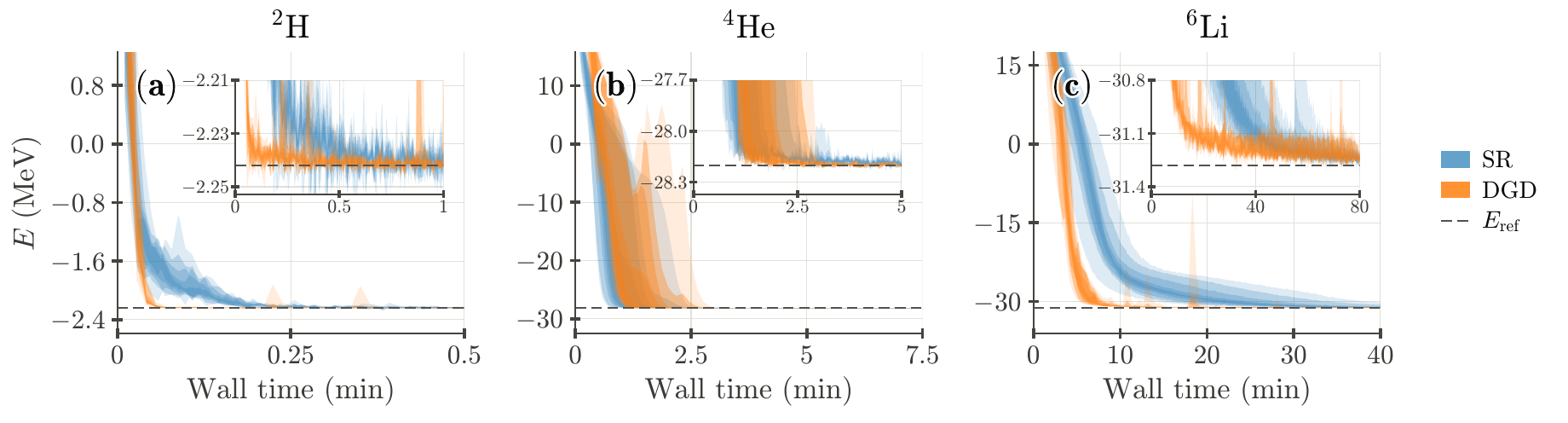}
    \caption{Wall time comparison between DGD and SR. Panels (a), (b), and (c) show results for $^2$H, $^4$He, and $^6$Li, respectively.}
    \label{fig:wall-time-comparison}
\end{figure*}

In addition to solving a linear system to obtain the update $\delta_n$,
computing the matrix elements of $M_H$ is also
more costly than estimating the elements of $M_\mathrm{SR}$.
As explained in the End Matter, the sum over $X'$ in Eq.~\eqref{eq:dgd-metric-computational}
brings in an additional cost.
In practice, the matrix elements $\braket{X\vert H\vert X'}$ and the wave function ratio
$\hat{\Psi}_\theta(X')/\hat{\Psi}_\theta(X)$ are already employed in the energy estimate since
\begin{align}
    E(\theta) = 
    \mathbb E_{X\sim\vert\Psi_\theta\vert^2} 
    \left[ \sum_{X'} \braket{X\vert H \vert X'}
            \frac{\hat{\Psi}_\theta(X')}{\hat{\Psi}_\theta(X)} 
         \right]  \ .
\end{align}
These quantities can therefore be stored and re-used with negligible cost.
Performing the sum over the connected configurations $X'$ in Eq.~\eqref{eq:dgd-metric-computational},
i.e.\ for samples such that $\braket{X\vert H\vert X'}\neq 0$,
is also manageable, as similar sums are already performed for calculating the energy at each iteration.
The main extra cost of DGD comes from the additional evaluations of the Jacobian $O_i(X')$
at the configurations $X'$ connected to samples $X$ in Eq.~\eqref{eq:dgd-metric-computational}.
This increases the cost of the backward pass performed at each iteration to compute the additional gradients
at the connected configurations $X'$.

\subsection{Wall time performance}

The efficiency of DGD is dictated by two competing factors.
On the one hand, the refined metric $M_H$ has been designed to improve the quality of the
parameter update $\delta$ at each iteration.
Compared to less precise steps, one expects a reduction of the total number of iterations
needed to converge to the energy minimum.
On the other hand, the numerical cost of a single iteration of the DGD optimizer
is greater than that of SR.

To test the balance between these two factors, we now provide a comparison between DGD and SR minimizations
in terms of wall time instead of iterations.
This should be taken as an initial attempt to assess the implementation cost of DGD
and compare it against SR in realistic physics settings.
At the moment, neither of these implementations is meant to be optimal in terms of speed.
Our goal is not so much to make each optimizer fast, but rather to quantify the importance
of using Hamiltonian geometry in the optimization process.
To obtain a fair comparison, we have
used the same level of sophistication
in the implementation for DGD and SR. 
Namely, we materialize the full metric in both cases 
and employ dense matrix solvers in parameter space.
Other approaches such as Krylov subspace methods which are more memory
and time-efficient, although less precise in general, are left out of the scope of this work.

In Fig.~\ref{fig:wall-time-comparison} we show energy minimizations for the automatically selected
hyperparameter settings for $^2\text{H}$, $^4\text{He}$ and $^6\text{Li}$ in terms of wall time.
This is the counterpart of Fig.~2
appearing in the Letter but with wall time on the horizontal axis.
The wall time given here is the number of iterations multiplied by the time per iteration of each optimizer, measured for each nucleus on a single NVIDIA H200 NVL GPU as the median over short dedicated runs.
Each panel shows 10 runs with different initializations for both SR and DGD.
The runs are depicted as filled bands with a linear opacity gradient with its innermost region
being the most opaque. 

The comparison of Fig.~2 in the main text to Fig.~\ref{fig:wall-time-comparison} shows that,
in terms of wall time, DGD is somewhat closer to SR than in 
terms of iteration number.
This is expected and we attribute this difference to the fact that 
the time per iteration of DGD is greater than that of SR, as discussed
in Sec.~\ref{app:numerical-algorithms}. 
However, DGD still converges in less wall time than SR for every system shown in Fig.~\ref{fig:wall-time-comparison}.
While at early iterations the energy minimization is similar in SR and DGD,
the difference in speed is largely due to the rapid convergence of DGD close to the minimum energy.
In contrast, SR tends to show longer tails as it approaches the minimum.
This is best seen in panel (b), where SR has an initial descent as steep as that of DGD,
but near $E_\text{ref}$ DGD converges the fastest.
As mentioned in the Letter, the metric $M_H$ used in DGD can be interpreted as a Generalized Gauss-Newton (GGN)
approximation of the Hessian of the energy. Near a minimum, when the energy $E(\theta)$ is close to $E_\text{gs}$,
the step $\delta$ is small enough that we can neglect the curvature of the NQS manifold and DGD approaches
Newton's method. We believe this explains its fast convergence close to the optimal value.

\section{Automatic hyperparameter selection}
\subsection{Quantitative performance evaluation}
\label{app:best-selection-criteria}

We now discuss the choice of hyperparameters for the optimization runs displayed in the main text.
We remind the reader that our choices attempt to be optimal across different systems and optimizers.
For each physical system, each optimizer, and each hyperparameter setting $s$,
we perform $N_\text{run}=10$ runs with different random seeds.
We recall that $s=(\eta,\lambda)$ for SR and $s=(\varepsilon,\lambda)$ for DGD.
For each run $r$ lasting $N_\text{iter}$ iterations, we record the statistical average energy $E_n(r)$
and its Monte Carlo error $\sigma_n(r)$ at each iteration $n$.
The performance of a setting $s$ is then quantified by a heuristic score assessing the ensemble
of its $N_\text{run}$ minimization runs.

Ultimately, the setting with the best score is automatically picked
when we compare performances between DGD and SR. This leaves some room
for fine-tuning the hyperparameters of the optimizers while reducing cherry-picking effects.
As discussed in the Letter, this adjustment of the hyperparameters is particularly important
for SR, whose performance is much more sensitive to their exact choice as we will discuss in
Sec.~\ref{app:hyperparam-exploration}.
We stress that we build this agnostic approach to provide a generic and unbiased comparison
framework for different optimizations in NQS. Our aim is to find optimizer-dependent conclusions,
as opposed to minimization- or seed-dependent assessments.

The performance score is designed to take into account two criteria: quality and speed.
Given a quality score $\mathcal Q(s)$ and a speed score $\mathcal S(s)$, both
in $[0,1]$ and defined below, the performance score of a setting $s$ is taken to be
\begin{equation}
  \mathcal P(s) = w\,\mathcal Q(s) + (1-w)\,\mathcal S(s), \qquad w\in[0,1].
  \label{eq:performance}
\end{equation}
Here, $w$ is a parameter which can be chosen at will to balance $\mathcal Q(s)$ and $\mathcal S(s)$.
The best setting $s$ of each optimizer is the one with the largest $\mathcal P(s)$.
In the numerical experiments we report in the Letter, we set $w=0.5$
but the final settings picked do not depend much on the exact value.
In the range $w\in[0.42, 1]$ the selected settings do not change at all.
For $w\in[0,0.42)$, they gradually change only in less than half of the systems.

\subsubsection{Reference energy}
To judge the performance of a setting, we first define a target reference energy
$E_\text{ref}$. Even if the exact energy $E_\mathrm{gs}$ is known from a different simulation,
a general NQS optimization of a complex system (e.g.\ nuclei with mass $A>4$)
may not have a direct benchmark to compare to.
Instead, we provide $E_\text{ref}$ as the lowest reliable energy that the given NQS ansatz
can demonstrably reach for the physical system under consideration.

We consider that $E_\text{ref}$ is reached asymptotically towards the end of the minimization process.
We evaluate the asymptotic energies over a
tail window in the last $T$ iterations of the run,
$\mathcal{N} = \{ n_\text{tail}, \dots, N_\text{iter}\}$
with $n_\text{tail}=N_\text{iter}-T+1$.
For each run $r$, we define a tail energy $\tilde E(r)$ as the median of the finite energies $E_n(r)$,
\begin{align*}
\tilde E(r) = \median_{n \in \mathcal{N}} E_n(r),
\end{align*}
and a tail error $\tilde \sigma(r)$ as the mean of the Monte Carlo errors $\sigma_n(r)$,
\begin{align*}
\tilde \sigma(r) = \mean_{n \in \mathcal{N}} \sigma_n(r). 
\end{align*}

A run is considered to have \emph{failed} if some $E_n(r)$ is not finite (the
run diverged), or if it ends more than $k_\text{fail}$ standard errors below the reference
ground-state energy $E_\text{gs}$ of the system~\footnote{Here, $E_\text{gs}$ is taken from exact diagonalization for spin systems and from experimental data for atomic nuclei.}, 
$\tilde E(r) < E_\text{gs}-k_\text{fail}\,\tilde\sigma(r)$,
which signals a probable deficiency of the Monte Carlo sampling in estimating the energy.
A run is considered \emph{reliable} if (i) it has not failed, (ii) its tail error $\tilde \sigma(r)$
is relatively small, i.e.\ $\tilde \sigma(r) \le \rho_\text{max}\,|E_\text{gs}|$, with $\rho_\text{max}$ a small constant
and (iii) the tail is a plateau in energy.
To automatically characterize if the tail of a run is a plateau, we compute the 
Theil--Sen estimator of the slope $\beta(r)$ of $E_n(r)$ over the tail window $n \in \mathcal{N}$.
For completeness, we recall that the Theil--Sen estimator of the slope
is defined as the median of the slopes obtained over all pairs of points $(n, E_n(r))$~\cite{Theil1992RankInvariantMethodLinear,Sen1968EstimatesRegressionCoefficient}.
Taking the median instead of the average, like in a least-squares method, makes the estimator insensitive
to isolated peaks in energy and other outliers.
We consider that the run has reached a plateau if the estimated slope satisfies
$|\beta(r)| \times T \le \tilde \sigma(r)$.
In other words, we look for runs that have a plateau within statistical uncertainties. 

Eventually, for a given physical system,  we evaluate the reference energy as
\begin{equation}
  E_\text{ref} = \min_{\text{optimizers}}\ \min_{\text{setting},s}\ \min_{r \in \text{reliable}(s)} \tilde E(r),
  \label{eq:eref}
\end{equation}
where the minimum is taken over all the optimizers, all their settings,
and all the \emph{reliable} runs. Consequently, $E_\text{ref}$ is the lowest
tail energy of any reliable run, and SR and DGD are judged against the same $E_\text{ref}$.
We denote by $\sigma_\text{ref}$ the tail error $\tilde \sigma(r)$ of the run
that attains the minimum in Eq.~\eqref{eq:eref}.
For
full-summation runs, which have no sampling error, the tail error in condition (iii) of a
reliable run is replaced by $2\cdot10^{-3}|\tilde E(r)|$, and $\sigma_\text{ref}$ is taken as $\sigma_\text{ref}=2\cdot10^{-3}|E_\text{ref}|/k_\text{band}$.

\subsubsection{Quality score}

Having defined a target energy $E_\text{ref}$ and uncertainty $\sigma_\text{ref}$,
we proceed to evaluate the quality of a setting $s$ based on the fraction of the runs
that manage to converge near $E_\text{ref}$.
For a given minimization run $r$, we define the convergence band as the set of iterations for which the energy is near the reference energy,
\begin{equation}
    \mathcal B(r)=\{n\,\vert\, E_n(r)\le E_\text{ref}+k_\text{band}\,\sigma_\text{ref}\} \ .
\end{equation}
We denote by $f_n(r)$ the fraction of the iterations from $n$ to the end of the run that belong to $\mathcal B(r)$.
We consider that a run $r$ has \emph{converged} if (i) all of its energies $E_n(r)$ are finite,
(ii) it spends at least a fraction $f_\text{min}$ of the tail window within the convergence band,
i.e.\ $f_{n_\text{tail}}(r) \ge f_\text{min}$,
and (iii) it does not significantly drift within the tail window, i.e.\
$|\beta(r)| \times T \le k_\text{band}\,\sigma_\text{ref}$.
The quality of a setting $s$ is then defined as the fraction of its runs that have converged, i.e.\
\begin{equation}
  \mathcal Q(s) = \frac{N_\text{conv}(s)}{N_\text{run}} \ ,
  \label{eq:quality}
\end{equation}
with $N_\text{conv}(s)$ the number of converged runs with setting $s$.
For hyperparameter choices that reach convergence within $N_\text{iter}$ iterations,
we expect the quality score to lie close to $1$, $\mathcal Q(s) \approx 1$.
In contrast, unstable minimizations will result in diverging or oscillating tail regions,
with very few energies settling into the convergence band so that $\mathcal Q(s) \approx 0$.

\subsubsection{Speed score}

Now that the quality of a setting $s$ is quantified, we proceed to the evaluation of its speed score, $\mathcal S(s)$.
We measure the speed of a run $r$ based on the number of iterations it takes for the minimization to settle
within the convergence band.
For each converged run, we define the arrival iteration $n_\text{arr}(r)$ as
the first iteration from which the optimization stays within the convergence band, i.e.\
\begin{equation}
    n_\text{arr}(r) = \min \{ n\in\mathcal B(r)\,\vert\, f_n(r)\geq f_\text{min} \} \, .
\end{equation}
By construction, since we restrict to converged runs,
the arrival iteration is before the tail region,
$n_\text{arr}(r) \leq n_\text{tail}$, and it is at the start of a series of values
that fit within the convergence band, $f_n(r)\geq f_\text{min}$.
The speed score $\mathcal S(s)$ of a hyperparameter setting $s$ is then defined as the
average fraction of the iterations in which the optimization has converged, 
\begin{align}
  \mathcal S(s) &= \frac{1}{N_\text{conv}(s)}\sum_{r \in \text{converged}(s)}
            \frac{N_{\text{iter}}-n_\text{arr}(r)}{N_{\text{iter}}} \nonumber \\
       &=
           1 - \frac{1}{N_\text{iter}N_\text{conv}(s)} \sum_{r\in\text{converged}(s)}n_\mathrm{arr}(r) \, .
  \label{eq:speed}
\end{align}
With this definition, a run that has not converged does not contribute to the speed score $\mathcal S(s)$, only to
the quality score $\mathcal Q(s)$. If the arrival iteration is close to the start of the run, $n_\text{arr}(r) \ll N_\text{iter}$, then the fraction of a run which is converged, $[N_{\text{iter}}-n_\text{arr}(r)]/N_{\text{iter}} \approx 1$ and the speed score will be close to $1$, $\mathcal S(s) \approx 1$. 

Clearly, while the quality score $\mathcal Q(s)$ of a setting can be close to $1$ if all runs converge, the speed score $\mathcal S(s)$ may still be far away from $1$ if the convergence is slow or unstable. 
We combine the quality and speed scores through the weighted average of Eq.~\eqref{eq:performance}. 
For a weight $w=1$, the best setting $s$ is the one with the most converged runs since the speed score $\mathcal S$ is irrelevant. 
Lowering $w$ lets a setting of lower quality $\mathcal Q$ win only if its converged runs
settle earlier on average, i.e.\ if it has a larger speed score $\mathcal S(s)$ to compensate for its lower quality.
In a few cases, some settings can have the same performance score $\mathcal P(s)$.
In those cases, ties are broken in the following order:
(i) by the highest speed score $\mathcal S(s)$, 
(ii) by the highest $\lambda$, and
(iii) by the highest $\varepsilon$ (DGD) or $\eta$ (SR).

\subsubsection{Final energy and number of iterations}

We use $T=N_{\text{iter}}/4$, $k_\text{band}=6$, $f_\text{min}=0.9$, $k_\text{fail}=5$, and $\rho_\text{max}=0.05$ for all the simulations displayed in this work. For a given optimizer, once a setting $s^\ast$ is deemed the best according to its performance score, Eq.~\eqref{eq:performance}, we provide a single estimate for the final energy and for the final number of iterations to convergence. More specifically, in Table~I and Table~II of the main text, we provide 
\begin{equation}
    \bar E = \bar E(s^\ast)= \median_{r\in\text{converged}(s^\ast)} \tilde E(r)
\end{equation}
as a representative value of the energy reached by the given setting. This value is accompanied by a dispersion measure $\Delta\bar E$ given in parentheses, computed as 
\begin{equation}    
    \Delta\bar E=\sqrt{\sigma_\text{SD}^2+\sigma_\text{MC}^2} \, ,
\end{equation}
where $\sigma_\text{SD}$ is the standard deviation of the tail energies $\tilde E(r)$ over the converged runs and $\sigma_\text{MC}$ is the median of the tail MC uncertainties $\tilde \sigma(r)$ over the same runs. 
In our simulations of atomic nuclei, we observe a typical ratio between these two dispersions of $\sigma_\text{MC}/\sigma_\text{SD}\approx 6$, both for SR and DGD.
For the full-summation calculations of spin systems, $\sigma_\text{MC}$ is set to zero. 

Similarly, we provide an estimate $\bar N$ of the typical value of the number of iterations to convergence.
This is computed as the median of the arrival iterations, rounded up to the closest integer,
across the converged runs with optimal settings,
\begin{equation}
    \bar N = \bar N(s^\ast) = \left\lceil \operatorname*{median}_{r\in\mathrm{converged}(s^\ast)}\, n_\mathrm{arr}(r) \right\rceil \, .
\end{equation}
In the tables, this value carries asymmetric errors, which are
given by its first and third quartiles.

\subsection{Hyperparameter exploration}
\label{app:hyperparam-exploration}
\begin{figure*}[p]
    \includegraphics[width=\textwidth]{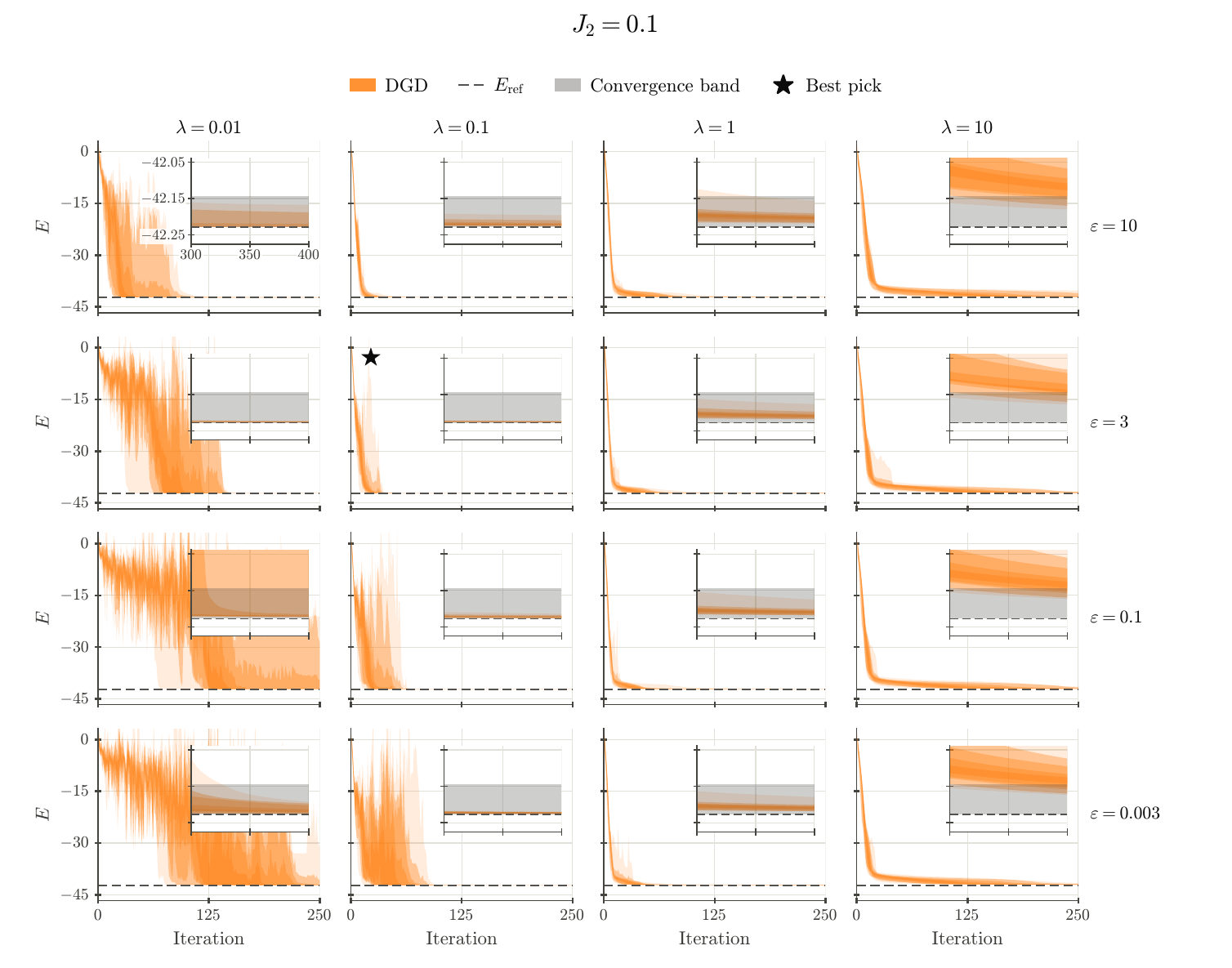}
    \caption{Energy minimization curves obtained with DGD for the spin system with $J_2=0.1$, with hyperparameter settings $(\varepsilon,\lambda)$.
    The grey band represents the convergence band set by $E_{\mathrm{ref}}$, $\sigma_{\mathrm{ref}}$
    and $k_{\text{band}}$.
    Here, $E_\text{ref}=-42.23$, and is set by DGD. \label{fig:tile-grids-spins-dgd-j2-0.1}}
\vspace{2\baselineskip}
\makeatletter\def\@captype{table}\makeatother  
\caption{\label{tab:scores-J2-01-dgd-w05} Performance scores of the settings for DGD with $J_2 = 0.1$ with $w = 0.5$. 
For each $\varepsilon$ (rows) and $\lambda$ (columns), the quality $\mathcal{Q}$, speed $\mathcal{S}$
and performance scores $\mathcal{P}$ are reported. The best performing setting is highlighted in boldface.}
\begin{ruledtabular}
\begin{tabular}{l@{\hspace{1.2em}}ccc@{\hspace{1.2em}}ccc@{\hspace{1.2em}}ccc@{\hspace{1.2em}}ccc}
 & \multicolumn{3}{c}{$\lambda = 0.01$} & \multicolumn{3}{c}{$\lambda = 0.1$} & \multicolumn{3}{c}{$\lambda = 1$} & \multicolumn{3}{c}{$\lambda = 10$} \\
\cline{2-4}\cline{5-7}\cline{8-10}\cline{11-13}
$\varepsilon$ & $\mathcal{Q}$ & $\mathcal{S}$ & $\mathcal{P}$ & $\mathcal{Q}$ & $\mathcal{S}$ & $\mathcal{P}$ & $\mathcal{Q}$ & $\mathcal{S}$ & $\mathcal{P}$ & $\mathcal{Q}$ & $\mathcal{S}$ & $\mathcal{P}$ \\
\hline
$10$ & 1.00 & 0.85 & 0.92 & 1.00 & 0.91 & 0.95 & 0.90 & 0.74 & 0.82 & 0.20 & 0.33 & 0.26 \\
$3$ & 1.00 & 0.77 & 0.88 & \textbf{1.00} & \textbf{0.93} & \textbf{0.97} & 1.00 & 0.75 & 0.87 & 0.20 & 0.31 & 0.26 \\
$0.1$ & 0.80 & 0.67 & 0.73 & 1.00 & 0.91 & 0.95 & 1.00 & 0.76 & 0.88 & 0.20 & 0.30 & 0.25 \\
$0.003$ & 0.90 & 0.60 & 0.75 & 1.00 & 0.87 & 0.93 & 1.00 & 0.77 & 0.88 & 0.20 & 0.30 & 0.25 \\
\end{tabular}
\end{ruledtabular}

\end{figure*}

\begin{figure*}[p]
    \includegraphics[width=\textwidth]{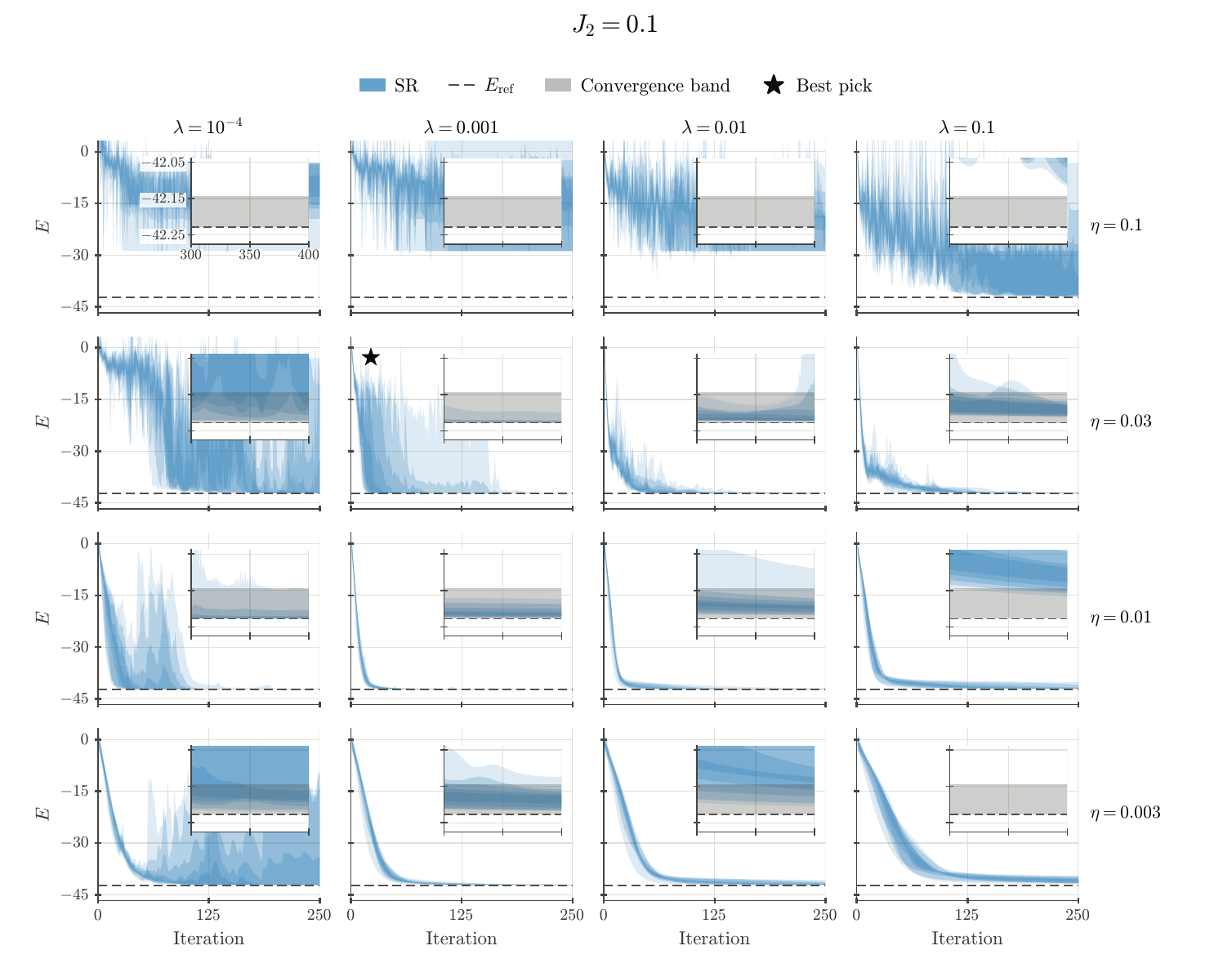}
    \caption{Same as Fig.~\ref{fig:tile-grids-spins-dgd-j2-0.1}, but for SR, with
    hyperparameter settings $(\eta,\lambda)$.\label{fig:tile-grids-spins-sr-j2-0.1}}
\vspace{2\baselineskip}
\makeatletter\def\@captype{table}\makeatother  
\caption{\label{tab:scores-J2-01-sr-w05} Same as Table~\ref{tab:scores-J2-01-dgd-w05}. The scores correspond to the hyperparameter settings of Fig.~\ref{fig:tile-grids-spins-sr-j2-0.1}.}
\begin{ruledtabular}
\begin{tabular}{l@{\hspace{1.2em}}ccc@{\hspace{1.2em}}ccc@{\hspace{1.2em}}ccc@{\hspace{1.2em}}ccc}
 & \multicolumn{3}{c}{$\lambda = 10^{-4}$} & \multicolumn{3}{c}{$\lambda = 0.001$} & \multicolumn{3}{c}{$\lambda = 0.01$} & \multicolumn{3}{c}{$\lambda = 0.1$} \\
\cline{2-4}\cline{5-7}\cline{8-10}\cline{11-13}
$\eta$ & $\mathcal{Q}$ & $\mathcal{S}$ & $\mathcal{P}$ & $\mathcal{Q}$ & $\mathcal{S}$ & $\mathcal{P}$ & $\mathcal{Q}$ & $\mathcal{S}$ & $\mathcal{P}$ & $\mathcal{Q}$ & $\mathcal{S}$ & $\mathcal{P}$ \\
\hline
$0.1$ & 0.00 & 0.00 & 0.00 & 0.00 & 0.00 & 0.00 & 0.00 & 0.00 & 0.00 & 0.00 & 0.00 & 0.00 \\
$0.03$ & 0.20 & 0.65 & 0.42 & \textbf{1.00} & \textbf{0.83} & \textbf{0.91} & 0.90 & 0.70 & 0.80 & 0.80 & 0.51 & 0.66 \\
$0.01$ & 0.90 & 0.85 & 0.87 & 1.00 & 0.81 & 0.91 & 0.90 & 0.67 & 0.78 & 0.10 & 0.25 & 0.17 \\
$0.003$ & 0.50 & 0.56 & 0.53 & 0.80 & 0.54 & 0.67 & 0.30 & 0.48 & 0.39 & 0.00 & 0.00 & 0.00 \\
\end{tabular}
\end{ruledtabular}

\end{figure*}

\begin{figure*}[p]
    \includegraphics[width=\linewidth]{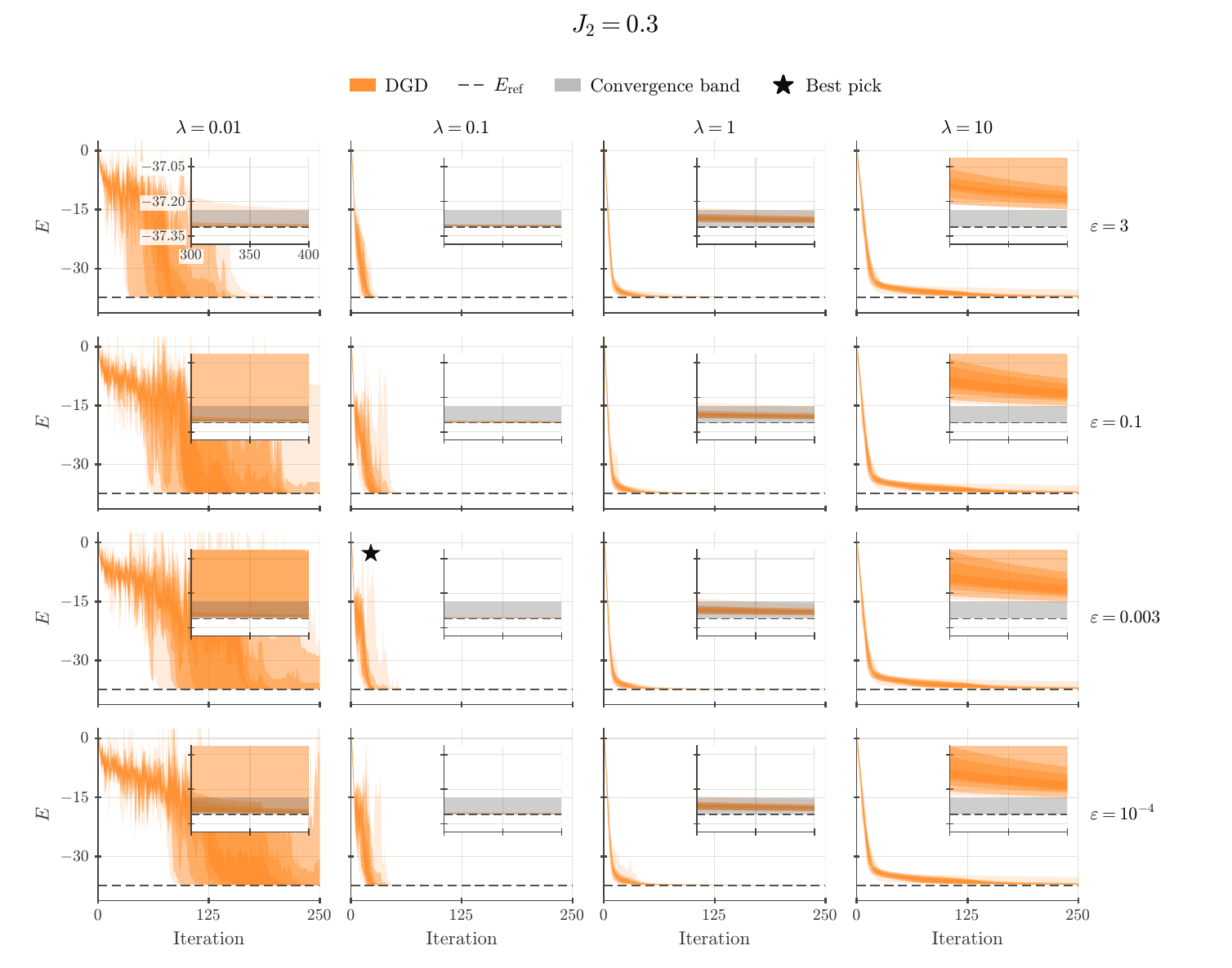}
    \caption{Energy minimization curves obtained with DGD for the spin system with
    $J_2=0.3$, with hyperparameter settings
    $(\varepsilon,\lambda)$. Here, $E_\text{ref}=-37.31$, and is set by DGD.}
    \label{fig:tile-grids-spins-dgd-j2-0.3}
\vspace{2\baselineskip}
\makeatletter\def\@captype{table}\makeatother  
\caption{\label{tab:scores-J2-03-dgd-w05} Same as Table~\ref{tab:scores-J2-01-dgd-w05}. The scores correspond to the hyperparameter settings of Fig.~\ref{fig:tile-grids-spins-dgd-j2-0.3}.}
\begin{ruledtabular}
\begin{tabular}{l@{\hspace{1.2em}}ccc@{\hspace{1.2em}}ccc@{\hspace{1.2em}}ccc@{\hspace{1.2em}}ccc}
 & \multicolumn{3}{c}{$\lambda = 0.01$} & \multicolumn{3}{c}{$\lambda = 0.1$} & \multicolumn{3}{c}{$\lambda = 1$} & \multicolumn{3}{c}{$\lambda = 10$} \\
\cline{2-4}\cline{5-7}\cline{8-10}\cline{11-13}
$\varepsilon$ & $\mathcal{Q}$ & $\mathcal{S}$ & $\mathcal{P}$ & $\mathcal{Q}$ & $\mathcal{S}$ & $\mathcal{P}$ & $\mathcal{Q}$ & $\mathcal{S}$ & $\mathcal{P}$ & $\mathcal{Q}$ & $\mathcal{S}$ & $\mathcal{P}$ \\
\hline
$3$ & 0.90 & 0.80 & 0.85 & 1.00 & 0.93 & 0.96 & 0.90 & 0.66 & 0.78 & 0.00 & 0.00 & 0.00 \\
$0.1$ & 0.90 & 0.65 & 0.77 & 1.00 & 0.92 & 0.96 & 0.90 & 0.68 & 0.79 & 0.00 & 0.00 & 0.00 \\
$0.003$ & 0.80 & 0.62 & 0.71 & \textbf{1.00} & \textbf{0.93} & \textbf{0.96} & 0.90 & 0.67 & 0.79 & 0.00 & 0.00 & 0.00 \\
$10^{-4}$ & 0.80 & 0.56 & 0.68 & 1.00 & 0.93 & 0.96 & 0.90 & 0.67 & 0.79 & 0.00 & 0.00 & 0.00 \\
\end{tabular}
\end{ruledtabular}

\end{figure*}

\begin{figure*}[p]
    \includegraphics[width=\linewidth]{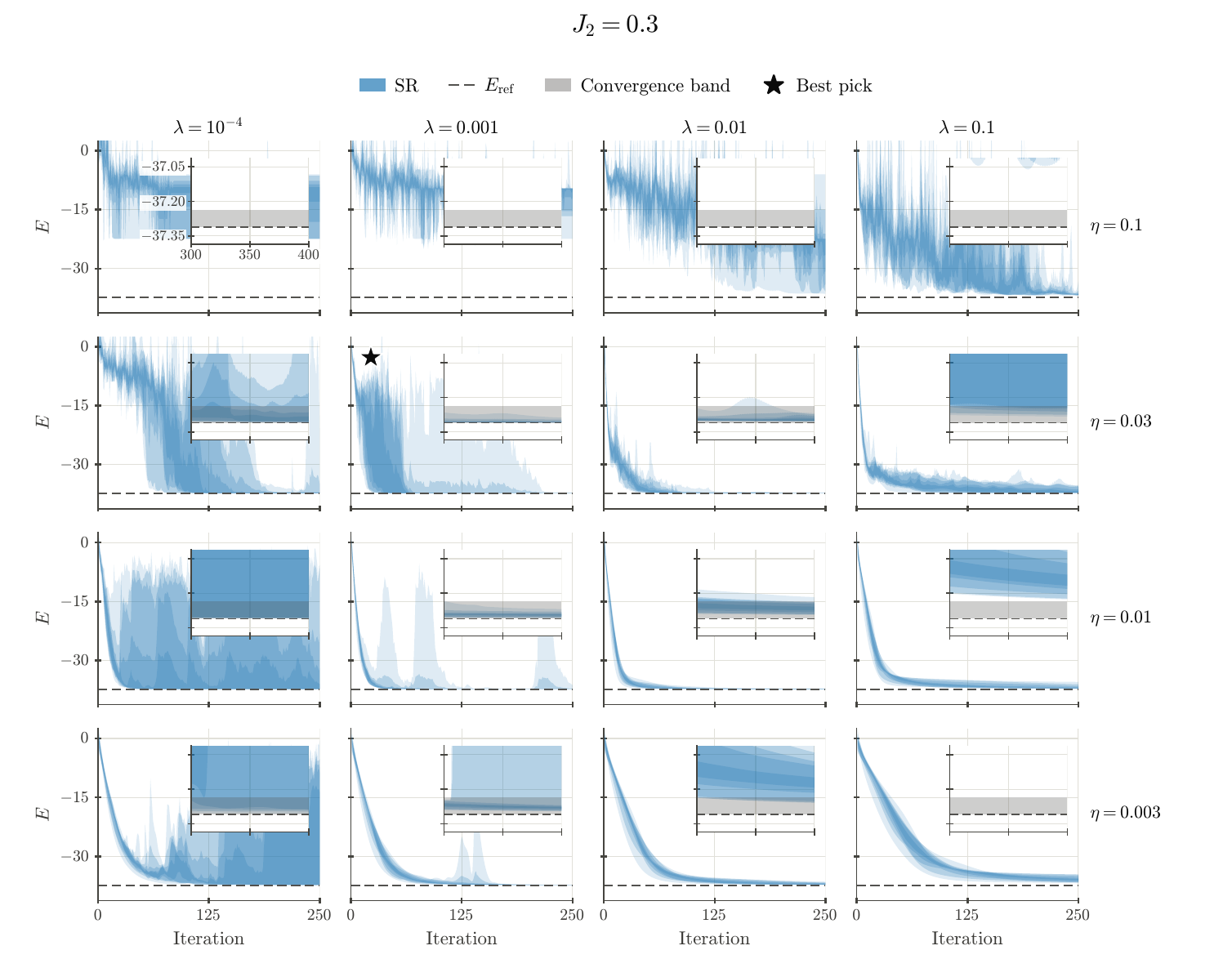}
    \caption{Same as Fig.~\ref{fig:tile-grids-spins-dgd-j2-0.3}, but for SR, with
    hyperparameter settings $(\eta,\lambda)$.}
    \label{fig:tile-grids-spins-sr-j2-0.3}
\vspace{2\baselineskip}
\makeatletter\def\@captype{table}\makeatother  
\caption{\label{tab:scores-J2-03-sr-w05} Same as Table~\ref{tab:scores-J2-01-dgd-w05}. The scores correspond to the hyperparameter settings of Fig.~\ref{fig:tile-grids-spins-sr-j2-0.3}.}
\begin{ruledtabular}
\begin{tabular}{l@{\hspace{1.2em}}ccc@{\hspace{1.2em}}ccc@{\hspace{1.2em}}ccc@{\hspace{1.2em}}ccc}
 & \multicolumn{3}{c}{$\lambda = 10^{-4}$} & \multicolumn{3}{c}{$\lambda = 0.001$} & \multicolumn{3}{c}{$\lambda = 0.01$} & \multicolumn{3}{c}{$\lambda = 0.1$} \\
\cline{2-4}\cline{5-7}\cline{8-10}\cline{11-13}
$\eta$ & $\mathcal{Q}$ & $\mathcal{S}$ & $\mathcal{P}$ & $\mathcal{Q}$ & $\mathcal{S}$ & $\mathcal{P}$ & $\mathcal{Q}$ & $\mathcal{S}$ & $\mathcal{P}$ & $\mathcal{Q}$ & $\mathcal{S}$ & $\mathcal{P}$ \\
\hline
$0.1$ & 0.00 & 0.00 & 0.00 & 0.00 & 0.00 & 0.00 & 0.00 & 0.00 & 0.00 & 0.00 & 0.00 & 0.00 \\
$0.03$ & 0.60 & 0.65 & 0.63 & \textbf{1.00} & \textbf{0.81} & \textbf{0.90} & 0.90 & 0.73 & 0.82 & 0.40 & 0.46 & 0.43 \\
$0.01$ & 0.60 & 0.84 & 0.72 & 1.00 & 0.76 & 0.88 & 0.60 & 0.66 & 0.63 & 0.00 & 0.00 & 0.00 \\
$0.003$ & 0.40 & 0.51 & 0.46 & 0.90 & 0.51 & 0.70 & 0.20 & 0.26 & 0.23 & 0.00 & 0.00 & 0.00 \\
\end{tabular}
\end{ruledtabular}

\end{figure*}

\begin{figure*}[p]
    \includegraphics[width=\linewidth]{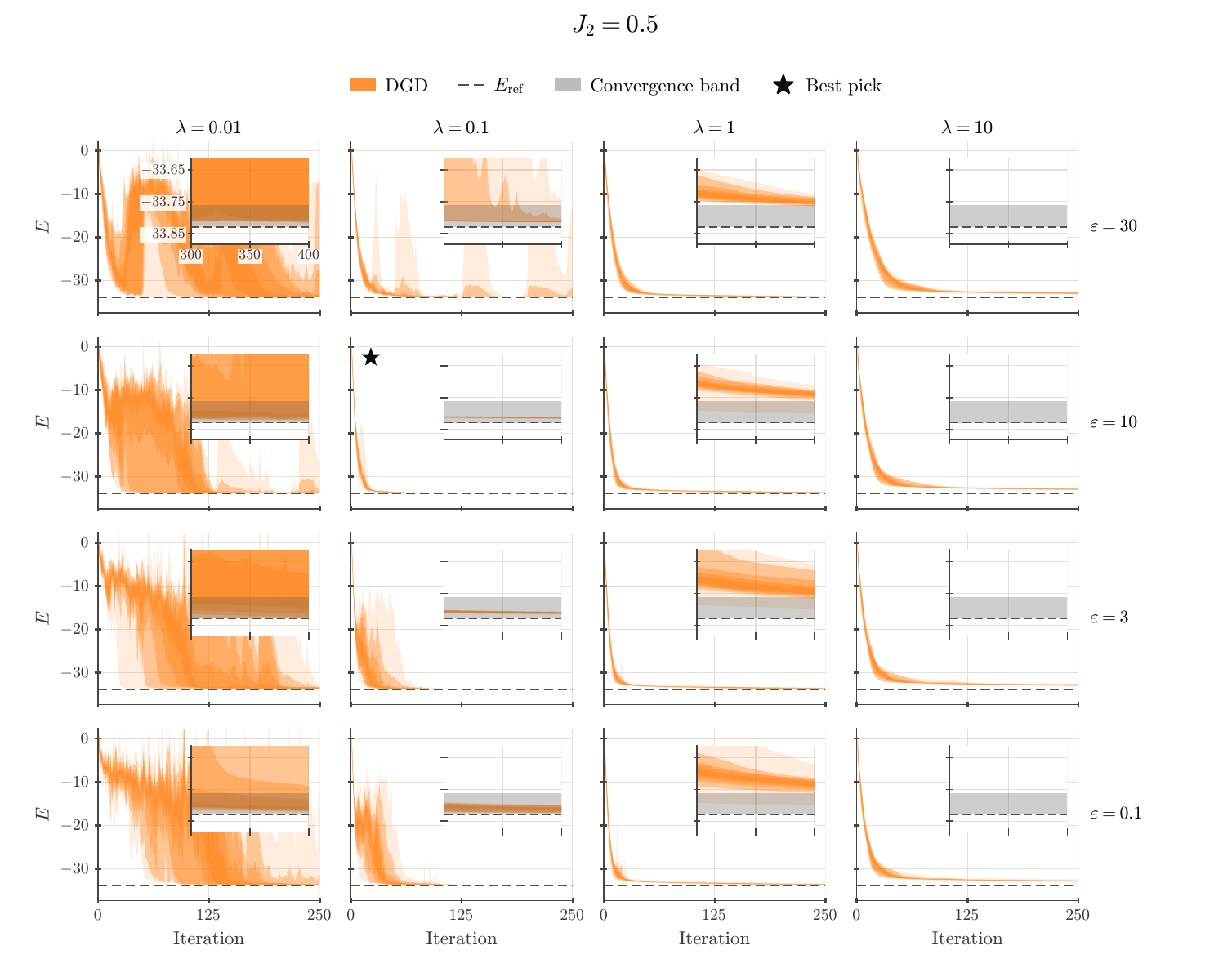}
    \caption{Energy minimization curves obtained with DGD for the spin system with
    $J_2=0.5$, with hyperparameter settings
    $(\varepsilon,\lambda)$. Here, $E_\text{ref}=-33.83$, and is set by DGD.}
    \label{fig:tile-grids-spins-dgd-j2-0.5}
\vspace{2\baselineskip}
\makeatletter\def\@captype{table}\makeatother  
\caption{\label{tab:scores-J2-05-dgd-w05} Same as Table~\ref{tab:scores-J2-01-dgd-w05}. The scores correspond to the hyperparameter settings of Fig.~\ref{fig:tile-grids-spins-dgd-j2-0.5}.}
\begin{ruledtabular}
\begin{tabular}{l@{\hspace{1.2em}}ccc@{\hspace{1.2em}}ccc@{\hspace{1.2em}}ccc@{\hspace{1.2em}}ccc}
 & \multicolumn{3}{c}{$\lambda = 0.01$} & \multicolumn{3}{c}{$\lambda = 0.1$} & \multicolumn{3}{c}{$\lambda = 1$} & \multicolumn{3}{c}{$\lambda = 10$} \\
\cline{2-4}\cline{5-7}\cline{8-10}\cline{11-13}
$\varepsilon$ & $\mathcal{Q}$ & $\mathcal{S}$ & $\mathcal{P}$ & $\mathcal{Q}$ & $\mathcal{S}$ & $\mathcal{P}$ & $\mathcal{Q}$ & $\mathcal{S}$ & $\mathcal{P}$ & $\mathcal{Q}$ & $\mathcal{S}$ & $\mathcal{P}$ \\
\hline
$30$ & 0.50 & 0.57 & 0.54 & 0.90 & 0.70 & 0.80 & 0.00 & 0.00 & 0.00 & 0.00 & 0.00 & 0.00 \\
$10$ & 0.70 & 0.68 & 0.69 & \textbf{1.00} & \textbf{0.78} & \textbf{0.89} & 0.10 & 0.53 & 0.32 & 0.00 & 0.00 & 0.00 \\
$3$ & 0.50 & 0.56 & 0.53 & 1.00 & 0.76 & 0.88 & 0.10 & 0.49 & 0.30 & 0.00 & 0.00 & 0.00 \\
$0.1$ & 0.70 & 0.56 & 0.63 & 1.00 & 0.71 & 0.85 & 0.10 & 0.57 & 0.34 & 0.00 & 0.00 & 0.00 \\
\end{tabular}
\end{ruledtabular}

\end{figure*}

\begin{figure*}[p]
    \includegraphics[width=\linewidth]{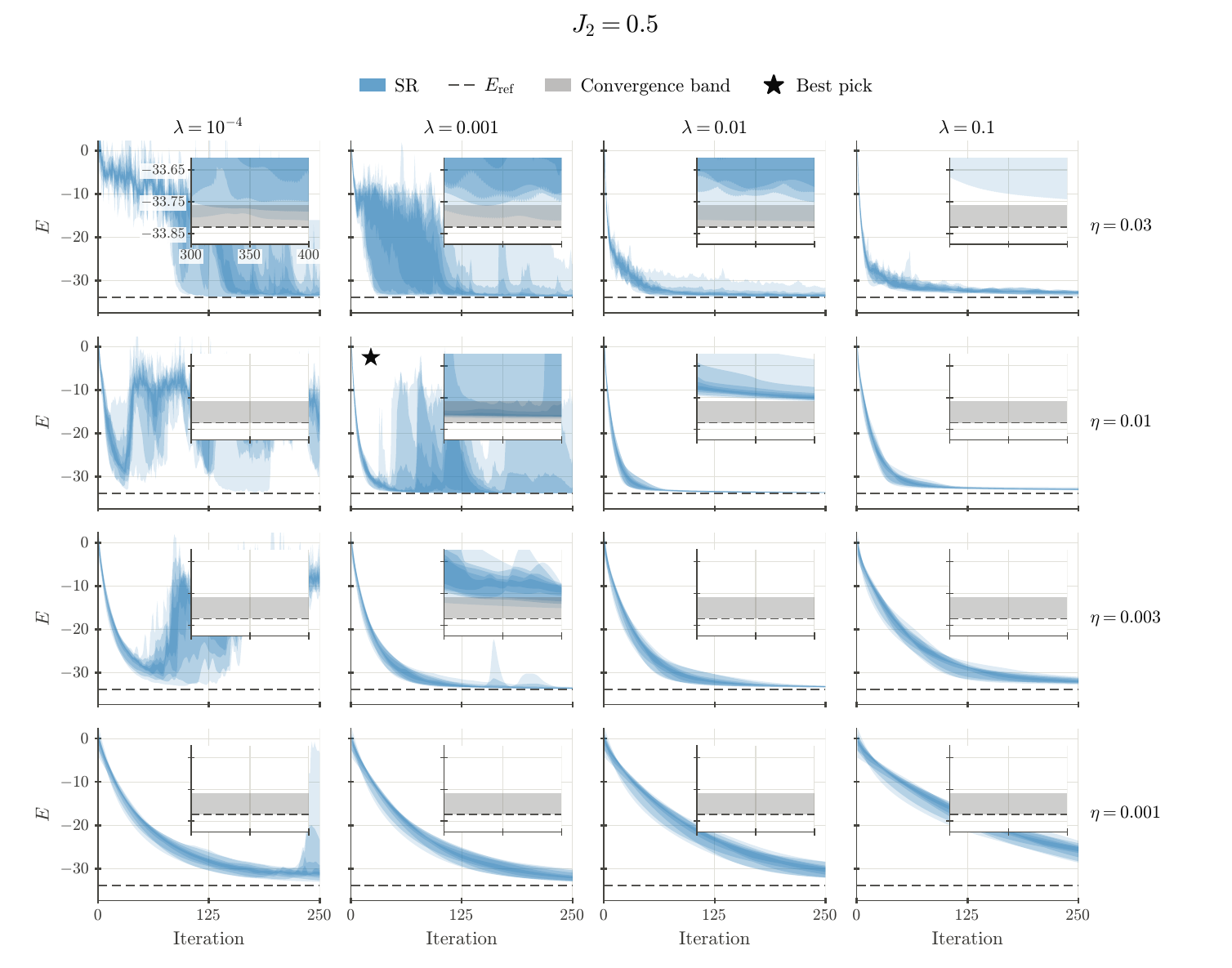}
    \caption{Same as Fig.~\ref{fig:tile-grids-spins-dgd-j2-0.5}, but for SR, with
    hyperparameter settings $(\eta,\lambda)$.}
    \label{fig:tile-grids-spins-sr-j2-0.5}
\vspace{2\baselineskip}
\makeatletter\def\@captype{table}\makeatother  
\caption{\label{tab:scores-J2-05-sr-w05} Same as Table~\ref{tab:scores-J2-01-dgd-w05}. The scores correspond to the hyperparameter settings of Fig.~\ref{fig:tile-grids-spins-sr-j2-0.5}.}
\begin{ruledtabular}
\begin{tabular}{l@{\hspace{1.2em}}ccc@{\hspace{1.2em}}ccc@{\hspace{1.2em}}ccc@{\hspace{1.2em}}ccc}
 & \multicolumn{3}{c}{$\lambda = 10^{-4}$} & \multicolumn{3}{c}{$\lambda = 0.001$} & \multicolumn{3}{c}{$\lambda = 0.01$} & \multicolumn{3}{c}{$\lambda = 0.1$} \\
\cline{2-4}\cline{5-7}\cline{8-10}\cline{11-13}
$\eta$ & $\mathcal{Q}$ & $\mathcal{S}$ & $\mathcal{P}$ & $\mathcal{Q}$ & $\mathcal{S}$ & $\mathcal{P}$ & $\mathcal{Q}$ & $\mathcal{S}$ & $\mathcal{P}$ & $\mathcal{Q}$ & $\mathcal{S}$ & $\mathcal{P}$ \\
\hline
$0.03$ & 0.10 & 0.47 & 0.28 & 0.10 & 0.46 & 0.28 & 0.10 & 0.78 & 0.44 & 0.00 & 0.00 & 0.00 \\
$0.01$ & 0.00 & 0.00 & 0.00 & \textbf{0.70} & \textbf{0.61} & \textbf{0.66} & 0.00 & 0.00 & 0.00 & 0.00 & 0.00 & 0.00 \\
$0.003$ & 0.00 & 0.00 & 0.00 & 0.10 & 0.37 & 0.23 & 0.00 & 0.00 & 0.00 & 0.00 & 0.00 & 0.00 \\
$0.001$ & 0.00 & 0.00 & 0.00 & 0.00 & 0.00 & 0.00 & 0.00 & 0.00 & 0.00 & 0.00 & 0.00 & 0.00 \\
\end{tabular}
\end{ruledtabular}

\end{figure*}

\begin{figure*}[p]
    \includegraphics[width=\linewidth]{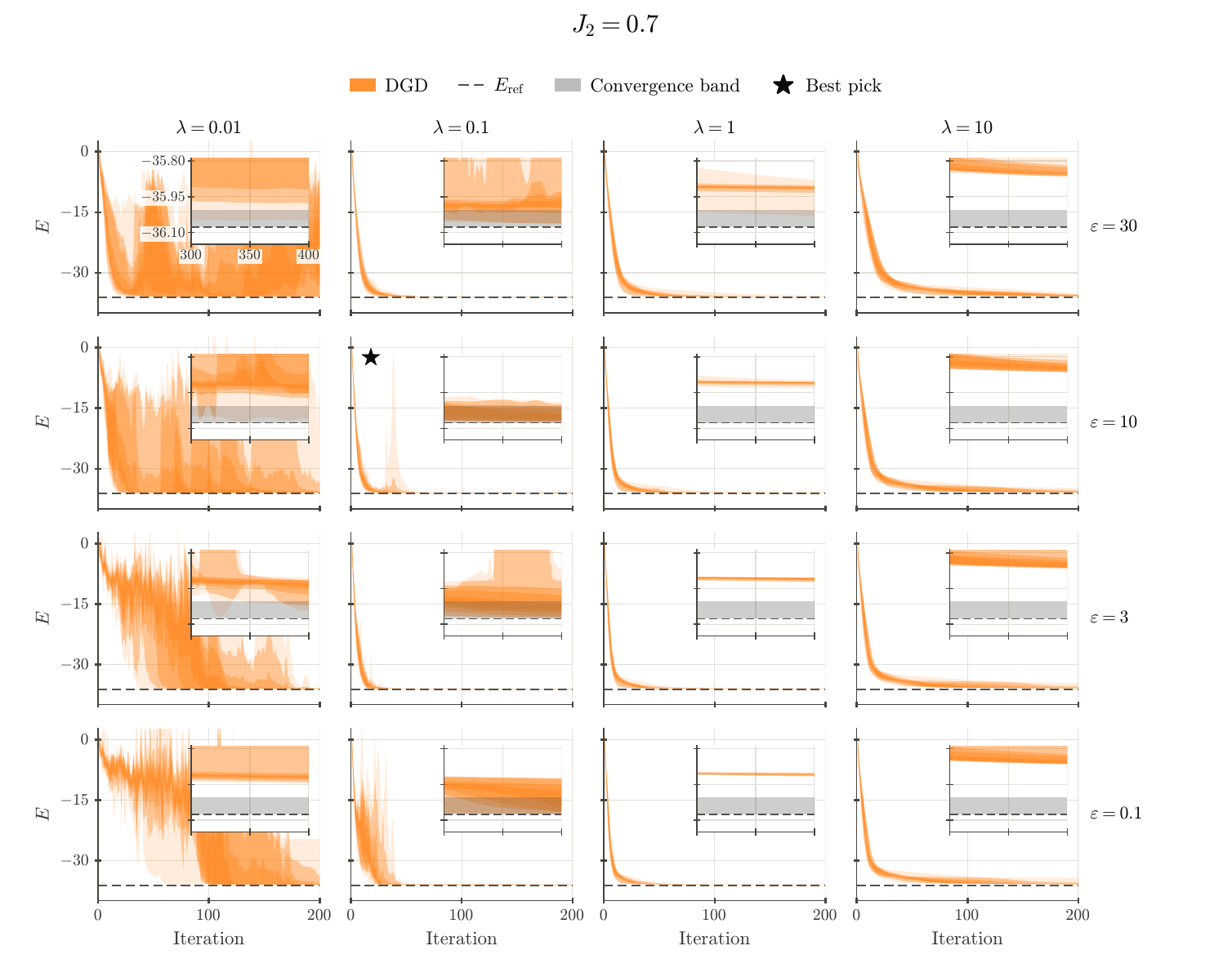}
    \caption{Energy minimization curves obtained with DGD for the spin system with
    $J_2=0.7$, with hyperparameter settings
    $(\varepsilon,\lambda)$. Here, $E_\text{ref}=-36.08$, and is set by DGD.}
    \label{fig:tile-grids-spins-dgd-j2-0.7}
\vspace{2\baselineskip}
\makeatletter\def\@captype{table}\makeatother  
\caption{\label{tab:scores-J2-07-dgd-w05} Same as Table~\ref{tab:scores-J2-01-dgd-w05}. The scores correspond to the hyperparameter settings of Fig.~\ref{fig:tile-grids-spins-dgd-j2-0.7}.}
\begin{ruledtabular}
\begin{tabular}{l@{\hspace{1.2em}}ccc@{\hspace{1.2em}}ccc@{\hspace{1.2em}}ccc@{\hspace{1.2em}}ccc}
 & \multicolumn{3}{c}{$\lambda = 0.01$} & \multicolumn{3}{c}{$\lambda = 0.1$} & \multicolumn{3}{c}{$\lambda = 1$} & \multicolumn{3}{c}{$\lambda = 10$} \\
\cline{2-4}\cline{5-7}\cline{8-10}\cline{11-13}
$\varepsilon$ & $\mathcal{Q}$ & $\mathcal{S}$ & $\mathcal{P}$ & $\mathcal{Q}$ & $\mathcal{S}$ & $\mathcal{P}$ & $\mathcal{Q}$ & $\mathcal{S}$ & $\mathcal{P}$ & $\mathcal{Q}$ & $\mathcal{S}$ & $\mathcal{P}$ \\
\hline
$30$ & 0.10 & 0.70 & 0.40 & 0.20 & 0.63 & 0.42 & 0.10 & 0.34 & 0.22 & 0.00 & 0.00 & 0.00 \\
$10$ & 0.10 & 0.32 & 0.21 & \textbf{0.70} & \textbf{0.56} & \textbf{0.63} & 0.00 & 0.00 & 0.00 & 0.00 & 0.00 & 0.00 \\
$3$ & 0.00 & 0.00 & 0.00 & 0.50 & 0.42 & 0.46 & 0.00 & 0.00 & 0.00 & 0.00 & 0.00 & 0.00 \\
$0.1$ & 0.00 & 0.00 & 0.00 & 0.20 & 0.74 & 0.47 & 0.00 & 0.00 & 0.00 & 0.00 & 0.00 & 0.00 \\
\end{tabular}
\end{ruledtabular}

\end{figure*}

\begin{figure*}[p]
    \includegraphics[width=\linewidth]{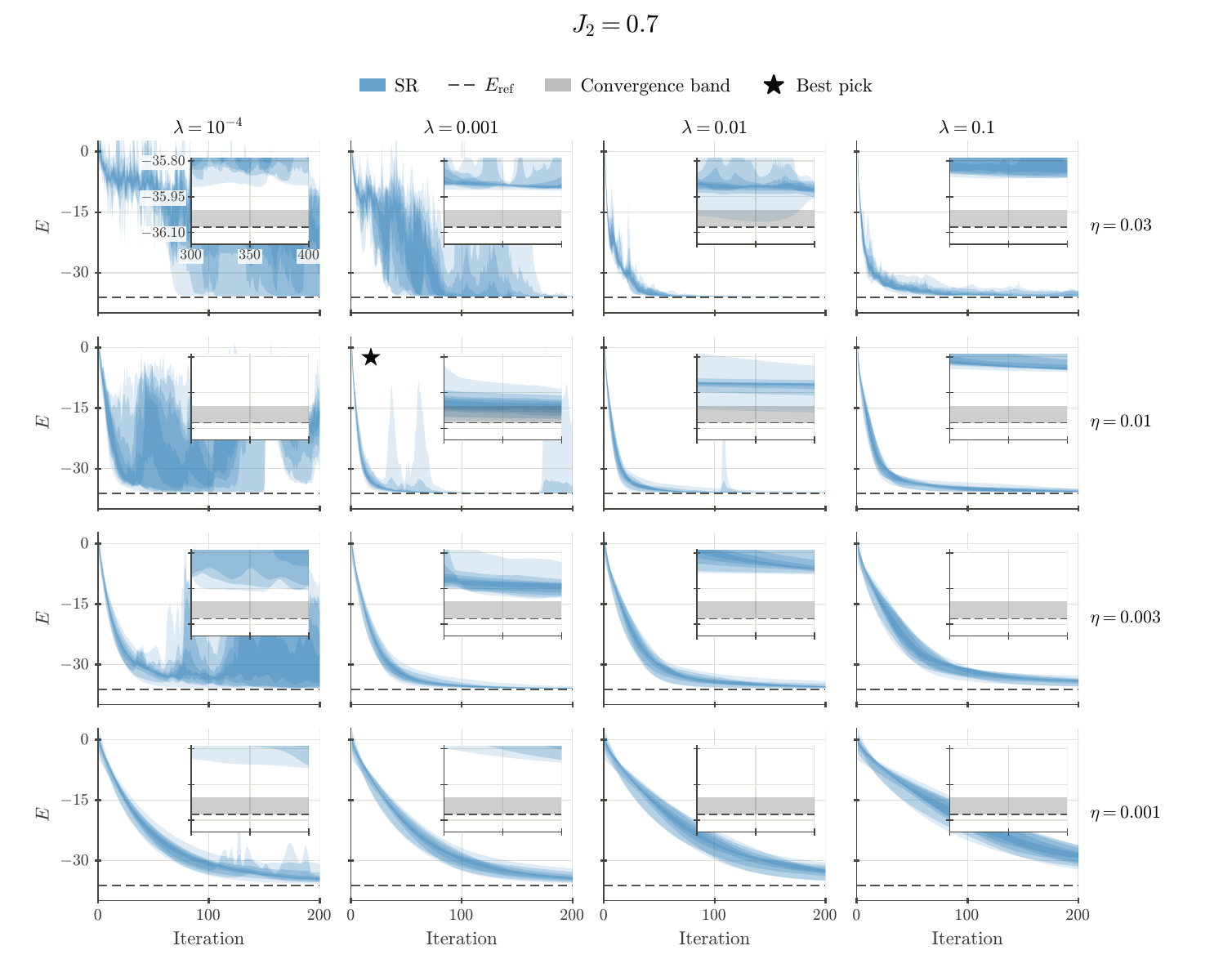}
    \caption{Same as Fig.~\ref{fig:tile-grids-spins-dgd-j2-0.7}, but for SR, with
    hyperparameter settings $(\eta,\lambda)$.}
    \label{fig:tile-grids-spins-sr-j2-0.7}
\vspace{2\baselineskip}
\makeatletter\def\@captype{table}\makeatother  
\caption{\label{tab:scores-J2-07-sr-w05} Same as Table~\ref{tab:scores-J2-01-dgd-w05}. The scores correspond to the hyperparameter settings of Fig.~\ref{fig:tile-grids-spins-sr-j2-0.7}.}
\begin{ruledtabular}
\begin{tabular}{l@{\hspace{1.2em}}ccc@{\hspace{1.2em}}ccc@{\hspace{1.2em}}ccc@{\hspace{1.2em}}ccc}
 & \multicolumn{3}{c}{$\lambda = 10^{-4}$} & \multicolumn{3}{c}{$\lambda = 0.001$} & \multicolumn{3}{c}{$\lambda = 0.01$} & \multicolumn{3}{c}{$\lambda = 0.1$} \\
\cline{2-4}\cline{5-7}\cline{8-10}\cline{11-13}
$\eta$ & $\mathcal{Q}$ & $\mathcal{S}$ & $\mathcal{P}$ & $\mathcal{Q}$ & $\mathcal{S}$ & $\mathcal{P}$ & $\mathcal{Q}$ & $\mathcal{S}$ & $\mathcal{P}$ & $\mathcal{Q}$ & $\mathcal{S}$ & $\mathcal{P}$ \\
\hline
$0.03$ & 0.00 & 0.00 & 0.00 & 0.00 & 0.00 & 0.00 & 0.00 & 0.00 & 0.00 & 0.00 & 0.00 & 0.00 \\
$0.01$ & 0.00 & 0.00 & 0.00 & \textbf{0.50} & \textbf{0.53} & \textbf{0.52} & 0.10 & 0.41 & 0.25 & 0.00 & 0.00 & 0.00 \\
$0.003$ & 0.00 & 0.00 & 0.00 & 0.00 & 0.00 & 0.00 & 0.00 & 0.00 & 0.00 & 0.00 & 0.00 & 0.00 \\
$0.001$ & 0.00 & 0.00 & 0.00 & 0.00 & 0.00 & 0.00 & 0.00 & 0.00 & 0.00 & 0.00 & 0.00 & 0.00 \\
\end{tabular}
\end{ruledtabular}

\end{figure*}

\begin{figure*}[p]
    \includegraphics[width=\linewidth]{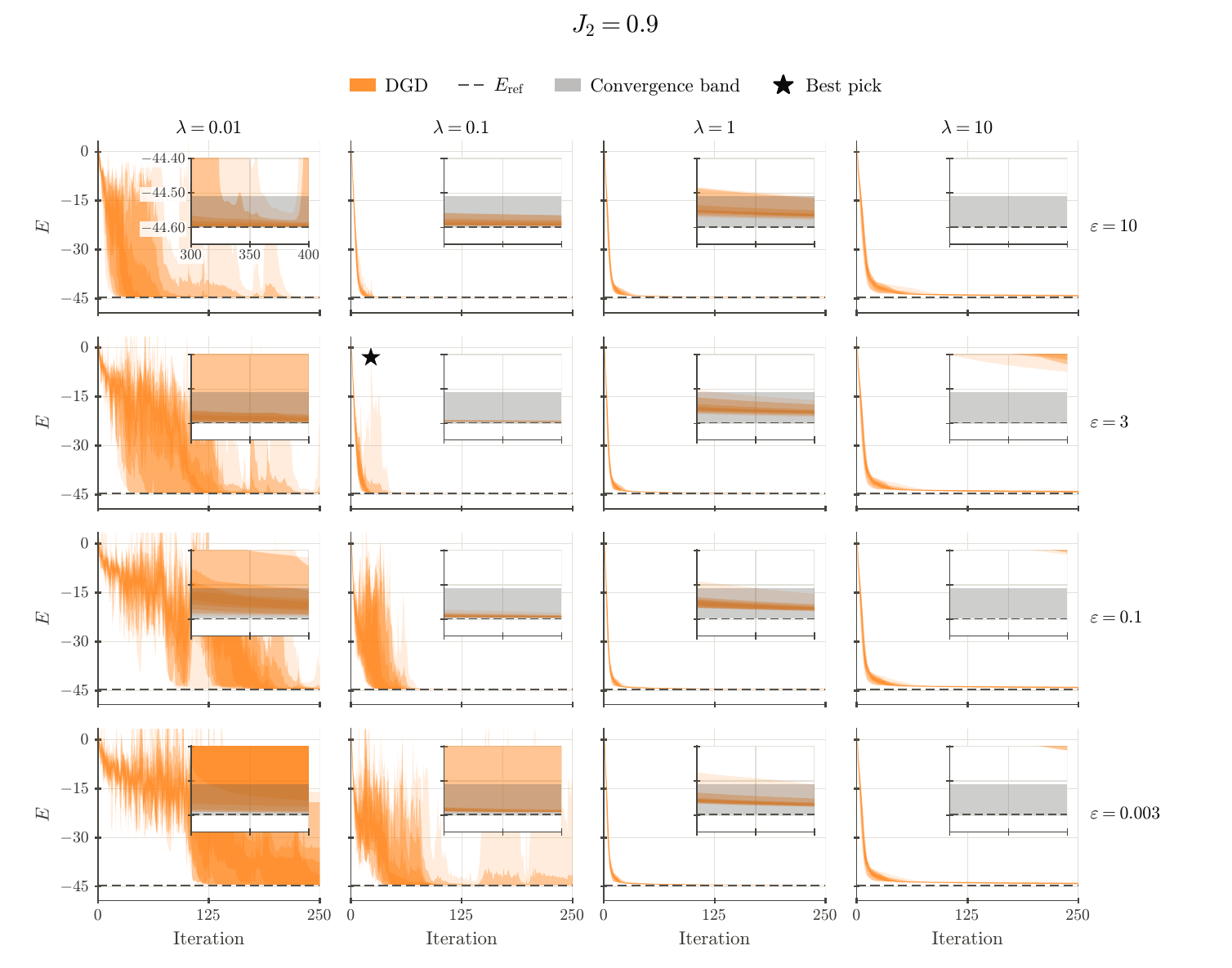}
    \caption{Energy minimization curves obtained with DGD for the spin system with
    $J_2=0.9$, with hyperparameter settings
    $(\varepsilon,\lambda)$. Here, $E_\text{ref}=-44.60$, and is set by DGD.}
    \label{fig:tile-grids-spins-dgd-j2-0.9}
\vspace{2\baselineskip}
\makeatletter\def\@captype{table}\makeatother  
\caption{\label{tab:scores-J2-09-dgd-w05} Same as Table~\ref{tab:scores-J2-01-dgd-w05}. The scores correspond to the hyperparameter settings of Fig.~\ref{fig:tile-grids-spins-dgd-j2-0.9}.}
\begin{ruledtabular}
\begin{tabular}{l@{\hspace{1.2em}}ccc@{\hspace{1.2em}}ccc@{\hspace{1.2em}}ccc@{\hspace{1.2em}}ccc}
 & \multicolumn{3}{c}{$\lambda = 0.01$} & \multicolumn{3}{c}{$\lambda = 0.1$} & \multicolumn{3}{c}{$\lambda = 1$} & \multicolumn{3}{c}{$\lambda = 10$} \\
\cline{2-4}\cline{5-7}\cline{8-10}\cline{11-13}
$\varepsilon$ & $\mathcal{Q}$ & $\mathcal{S}$ & $\mathcal{P}$ & $\mathcal{Q}$ & $\mathcal{S}$ & $\mathcal{P}$ & $\mathcal{Q}$ & $\mathcal{S}$ & $\mathcal{P}$ & $\mathcal{Q}$ & $\mathcal{S}$ & $\mathcal{P}$ \\
\hline
$10$ & 0.90 & 0.77 & 0.84 & 1.00 & 0.86 & 0.93 & 0.80 & 0.61 & 0.71 & 0.00 & 0.00 & 0.00 \\
$3$ & 0.90 & 0.67 & 0.79 & \textbf{1.00} & \textbf{0.90} & \textbf{0.95} & 0.90 & 0.61 & 0.76 & 0.00 & 0.00 & 0.00 \\
$0.1$ & 0.60 & 0.50 & 0.55 & 1.00 & 0.85 & 0.93 & 0.90 & 0.61 & 0.76 & 0.00 & 0.00 & 0.00 \\
$0.003$ & 0.40 & 0.62 & 0.51 & 0.90 & 0.79 & 0.84 & 0.90 & 0.62 & 0.76 & 0.00 & 0.00 & 0.00 \\
\end{tabular}
\end{ruledtabular}

\end{figure*}

\begin{figure*}[p]
    \includegraphics[width=\linewidth]{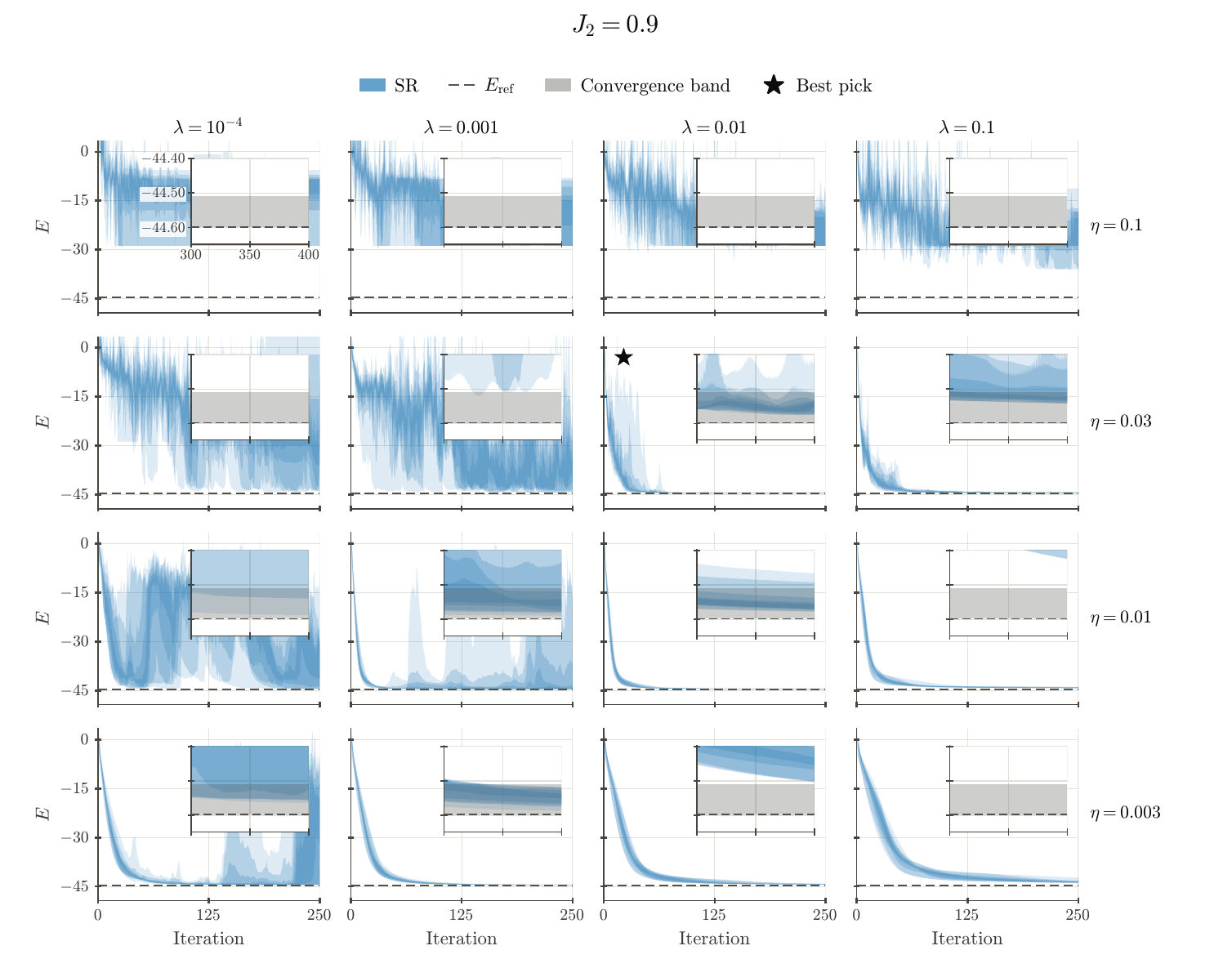}
    \caption{Same as Fig.~\ref{fig:tile-grids-spins-dgd-j2-0.9}, but for SR, with
    hyperparameter settings $(\eta,\lambda)$.}
    \label{fig:tile-grids-spins-sr-j2-0.9}
\vspace{2\baselineskip}
\makeatletter\def\@captype{table}\makeatother  
\caption{\label{tab:scores-J2-09-sr-w05} Same as Table~\ref{tab:scores-J2-01-dgd-w05}. The scores correspond to the hyperparameter settings of Fig.~\ref{fig:tile-grids-spins-sr-j2-0.9}.}
\begin{ruledtabular}
\begin{tabular}{l@{\hspace{1.2em}}ccc@{\hspace{1.2em}}ccc@{\hspace{1.2em}}ccc@{\hspace{1.2em}}ccc}
 & \multicolumn{3}{c}{$\lambda = 10^{-4}$} & \multicolumn{3}{c}{$\lambda = 0.001$} & \multicolumn{3}{c}{$\lambda = 0.01$} & \multicolumn{3}{c}{$\lambda = 0.1$} \\
\cline{2-4}\cline{5-7}\cline{8-10}\cline{11-13}
$\eta$ & $\mathcal{Q}$ & $\mathcal{S}$ & $\mathcal{P}$ & $\mathcal{Q}$ & $\mathcal{S}$ & $\mathcal{P}$ & $\mathcal{Q}$ & $\mathcal{S}$ & $\mathcal{P}$ & $\mathcal{Q}$ & $\mathcal{S}$ & $\mathcal{P}$ \\
\hline
$0.1$ & 0.00 & 0.00 & 0.00 & 0.00 & 0.00 & 0.00 & 0.00 & 0.00 & 0.00 & 0.00 & 0.00 & 0.00 \\
$0.03$ & 0.00 & 0.00 & 0.00 & 0.00 & 0.00 & 0.00 & \textbf{0.80} & \textbf{0.64} & \textbf{0.72} & 0.60 & 0.43 & 0.52 \\
$0.01$ & 0.20 & 0.35 & 0.28 & 0.60 & 0.69 & 0.65 & 0.80 & 0.56 & 0.68 & 0.00 & 0.00 & 0.00 \\
$0.003$ & 0.30 & 0.54 & 0.42 & 0.60 & 0.47 & 0.53 & 0.00 & 0.00 & 0.00 & 0.00 & 0.00 & 0.00 \\
\end{tabular}
\end{ruledtabular}

\end{figure*}

\begin{figure*}[p]
    \includegraphics[width=\linewidth]{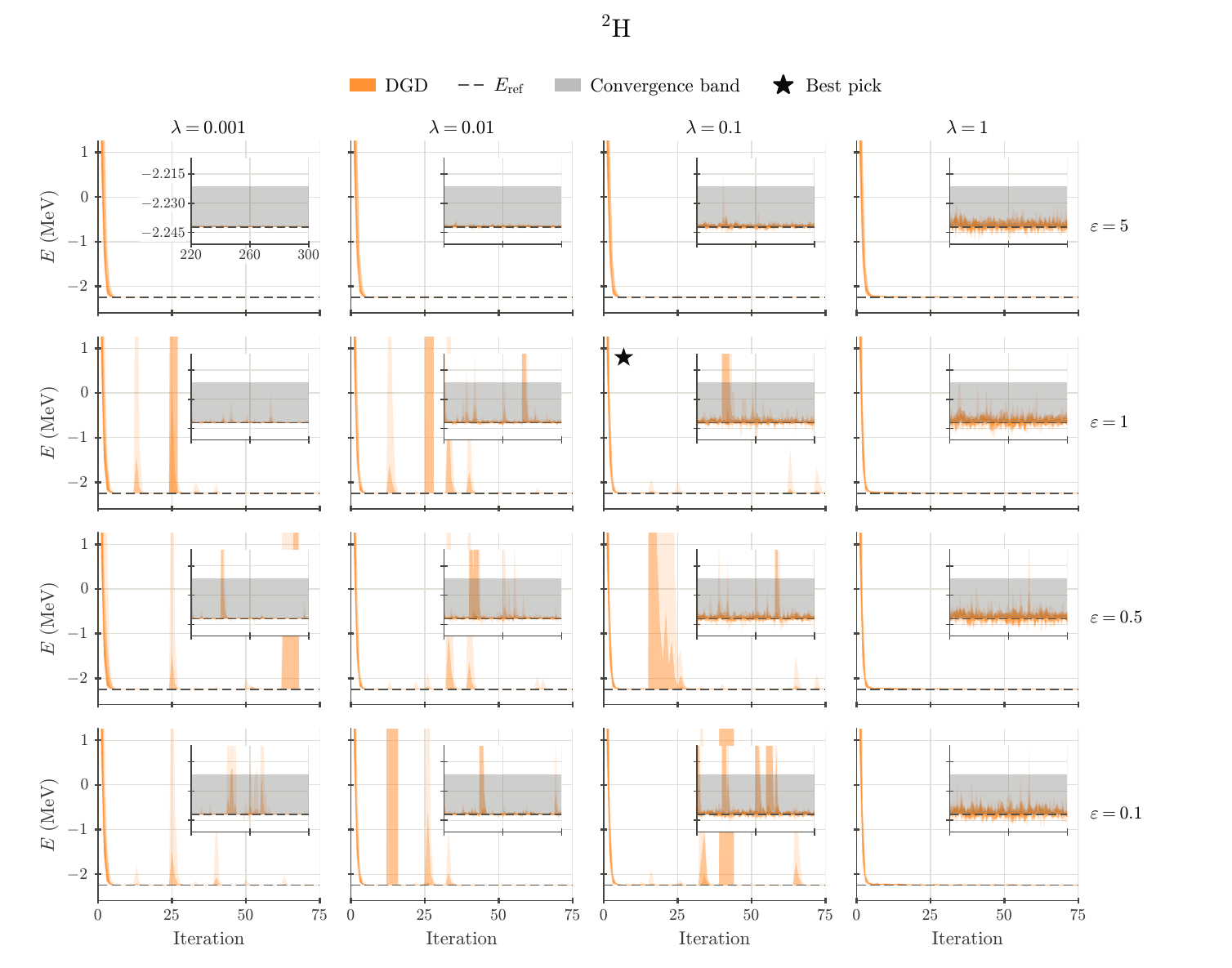}
    \caption{Energy minimization curves obtained with DGD for the deuteron ($^2$H), with hyperparameter settings $(\varepsilon,\lambda)$. Here, $E_\text{ref}=-2.242$ MeV, and is set by DGD.}
    \label{fig:tile-grids-nuclei-dgd-deuteron}
\vspace{2\baselineskip}
\makeatletter\def\@captype{table}\makeatother  
\caption{\label{tab:scores-deuteron-dgd-w05} Same as Table~\ref{tab:scores-J2-01-dgd-w05}. The scores correspond to the hyperparameter settings of Fig.~\ref{fig:tile-grids-nuclei-dgd-deuteron}.}
\begin{ruledtabular}
\begin{tabular}{l@{\hspace{1.2em}}ccc@{\hspace{1.2em}}ccc@{\hspace{1.2em}}ccc@{\hspace{1.2em}}ccc}
 & \multicolumn{3}{c}{$\lambda = 0.001$} & \multicolumn{3}{c}{$\lambda = 0.01$} & \multicolumn{3}{c}{$\lambda = 0.1$} & \multicolumn{3}{c}{$\lambda = 1$} \\
\cline{2-4}\cline{5-7}\cline{8-10}\cline{11-13}
$\varepsilon$ & $\mathcal{Q}$ & $\mathcal{S}$ & $\mathcal{P}$ & $\mathcal{Q}$ & $\mathcal{S}$ & $\mathcal{P}$ & $\mathcal{Q}$ & $\mathcal{S}$ & $\mathcal{P}$ & $\mathcal{Q}$ & $\mathcal{S}$ & $\mathcal{P}$ \\
\hline
$5$ & 1.00 & 0.99 & 0.99 & 1.00 & 0.99 & 0.99 & 1.00 & 0.99 & 0.99 & 1.00 & 0.98 & 0.99 \\
$1$ & 0.90 & 0.99 & 0.94 & 0.90 & 0.99 & 0.94 & \textbf{1.00} & \textbf{0.99} & \textbf{0.99} & 1.00 & 0.98 & 0.99 \\
$0.5$ & 0.90 & 0.99 & 0.94 & 0.90 & 0.99 & 0.94 & 1.00 & 0.99 & 0.99 & 1.00 & 0.99 & 0.99 \\
$0.1$ & 0.90 & 0.99 & 0.94 & 0.80 & 0.99 & 0.89 & 0.80 & 0.99 & 0.89 & 1.00 & 0.99 & 0.99 \\
\end{tabular}
\end{ruledtabular}

\end{figure*}

\begin{figure*}[p]
    \includegraphics[width=\linewidth]{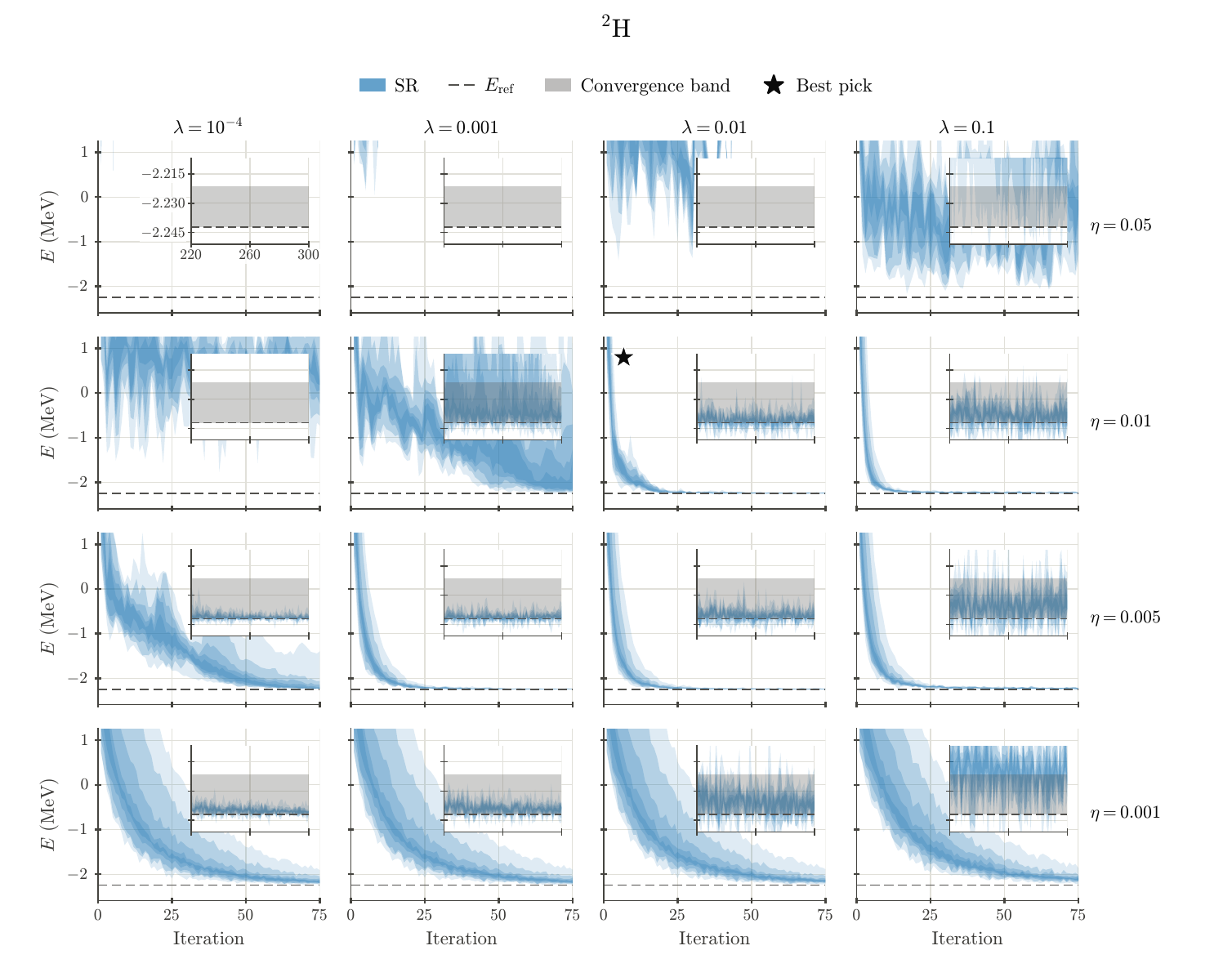}
    \caption{Same as Fig.~\ref{fig:tile-grids-nuclei-dgd-deuteron}, but for SR, with hyperparameter settings $(\eta,\lambda)$.}
    \label{fig:tile-grids-nuclei-sr-deuteron}
\vspace{2\baselineskip}
\makeatletter\def\@captype{table}\makeatother  
\caption{\label{tab:scores-deuteron-sr-w05} Same as Table~\ref{tab:scores-J2-01-dgd-w05}. The scores correspond to the hyperparameter settings of Fig.~\ref{fig:tile-grids-nuclei-sr-deuteron}.}
\begin{ruledtabular}
\begin{tabular}{l@{\hspace{1.2em}}ccc@{\hspace{1.2em}}ccc@{\hspace{1.2em}}ccc@{\hspace{1.2em}}ccc}
 & \multicolumn{3}{c}{$\lambda = 10^{-4}$} & \multicolumn{3}{c}{$\lambda = 0.001$} & \multicolumn{3}{c}{$\lambda = 0.01$} & \multicolumn{3}{c}{$\lambda = 0.1$} \\
\cline{2-4}\cline{5-7}\cline{8-10}\cline{11-13}
$\eta$ & $\mathcal{Q}$ & $\mathcal{S}$ & $\mathcal{P}$ & $\mathcal{Q}$ & $\mathcal{S}$ & $\mathcal{P}$ & $\mathcal{Q}$ & $\mathcal{S}$ & $\mathcal{P}$ & $\mathcal{Q}$ & $\mathcal{S}$ & $\mathcal{P}$ \\
\hline
$0.05$ & 0.00 & 0.00 & 0.00 & 0.00 & 0.00 & 0.00 & 0.00 & 0.00 & 0.00 & 0.10 & 0.25 & 0.17 \\
$0.01$ & 0.00 & 0.00 & 0.00 & 0.70 & 0.58 & 0.64 & \textbf{1.00} & \textbf{0.93} & \textbf{0.97} & 1.00 & 0.88 & 0.94 \\
$0.005$ & 1.00 & 0.68 & 0.84 & 1.00 & 0.92 & 0.96 & 1.00 & 0.92 & 0.96 & 0.60 & 0.65 & 0.62 \\
$0.001$ & 1.00 & 0.64 & 0.82 & 1.00 & 0.64 & 0.82 & 0.90 & 0.47 & 0.69 & 0.00 & 0.00 & 0.00 \\
\end{tabular}
\end{ruledtabular}

\end{figure*}

\begin{figure*}[p]
    \includegraphics[width=\linewidth]{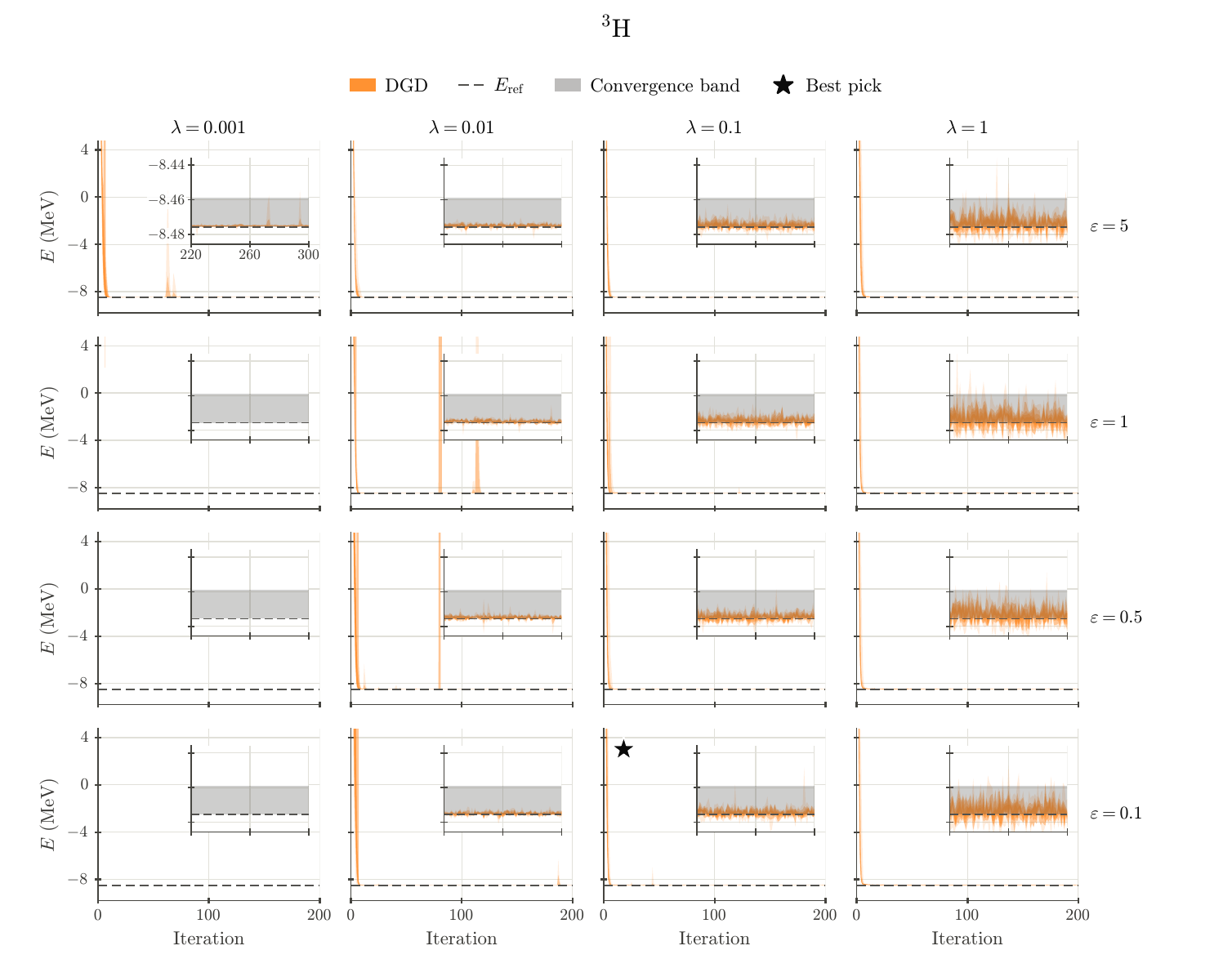}
    \caption{Energy minimization curves obtained with DGD for the triton ($^3$H), with hyperparameter settings $(\varepsilon,\lambda)$. Here, $E_\text{ref}=-8.48$ MeV, and is set by DGD.}
    \label{fig:tile-grids-nuclei-dgd-triton}
\vspace{2\baselineskip}
\makeatletter\def\@captype{table}\makeatother  
\caption{\label{tab:scores-triton-dgd-w05} Same as Table~\ref{tab:scores-J2-01-dgd-w05}. The scores correspond to the hyperparameter settings of Fig.~\ref{fig:tile-grids-nuclei-dgd-triton}.}
\begin{ruledtabular}
\begin{tabular}{l@{\hspace{1.2em}}ccc@{\hspace{1.2em}}ccc@{\hspace{1.2em}}ccc@{\hspace{1.2em}}ccc}
 & \multicolumn{3}{c}{$\lambda = 0.001$} & \multicolumn{3}{c}{$\lambda = 0.01$} & \multicolumn{3}{c}{$\lambda = 0.1$} & \multicolumn{3}{c}{$\lambda = 1$} \\
\cline{2-4}\cline{5-7}\cline{8-10}\cline{11-13}
$\varepsilon$ & $\mathcal{Q}$ & $\mathcal{S}$ & $\mathcal{P}$ & $\mathcal{Q}$ & $\mathcal{S}$ & $\mathcal{P}$ & $\mathcal{Q}$ & $\mathcal{S}$ & $\mathcal{P}$ & $\mathcal{Q}$ & $\mathcal{S}$ & $\mathcal{P}$ \\
\hline
$5$ & 0.90 & 0.95 & 0.92 & 1.00 & 0.98 & 0.99 & 1.00 & 0.98 & 0.99 & 1.00 & 0.94 & 0.97 \\
$1$ & 0.00 & 0.00 & 0.00 & 0.80 & 0.98 & 0.89 & 1.00 & 0.98 & 0.99 & 1.00 & 0.94 & 0.97 \\
$0.5$ & 0.00 & 0.00 & 0.00 & 0.80 & 0.98 & 0.89 & 1.00 & 0.98 & 0.99 & 1.00 & 0.93 & 0.96 \\
$0.1$ & 0.00 & 0.00 & 0.00 & 0.70 & 0.97 & 0.84 & \textbf{1.00} & \textbf{0.98} & \textbf{0.99} & 1.00 & 0.94 & 0.97 \\
\end{tabular}
\end{ruledtabular}

\end{figure*}

\begin{figure*}[p]
    \includegraphics[width=\linewidth]{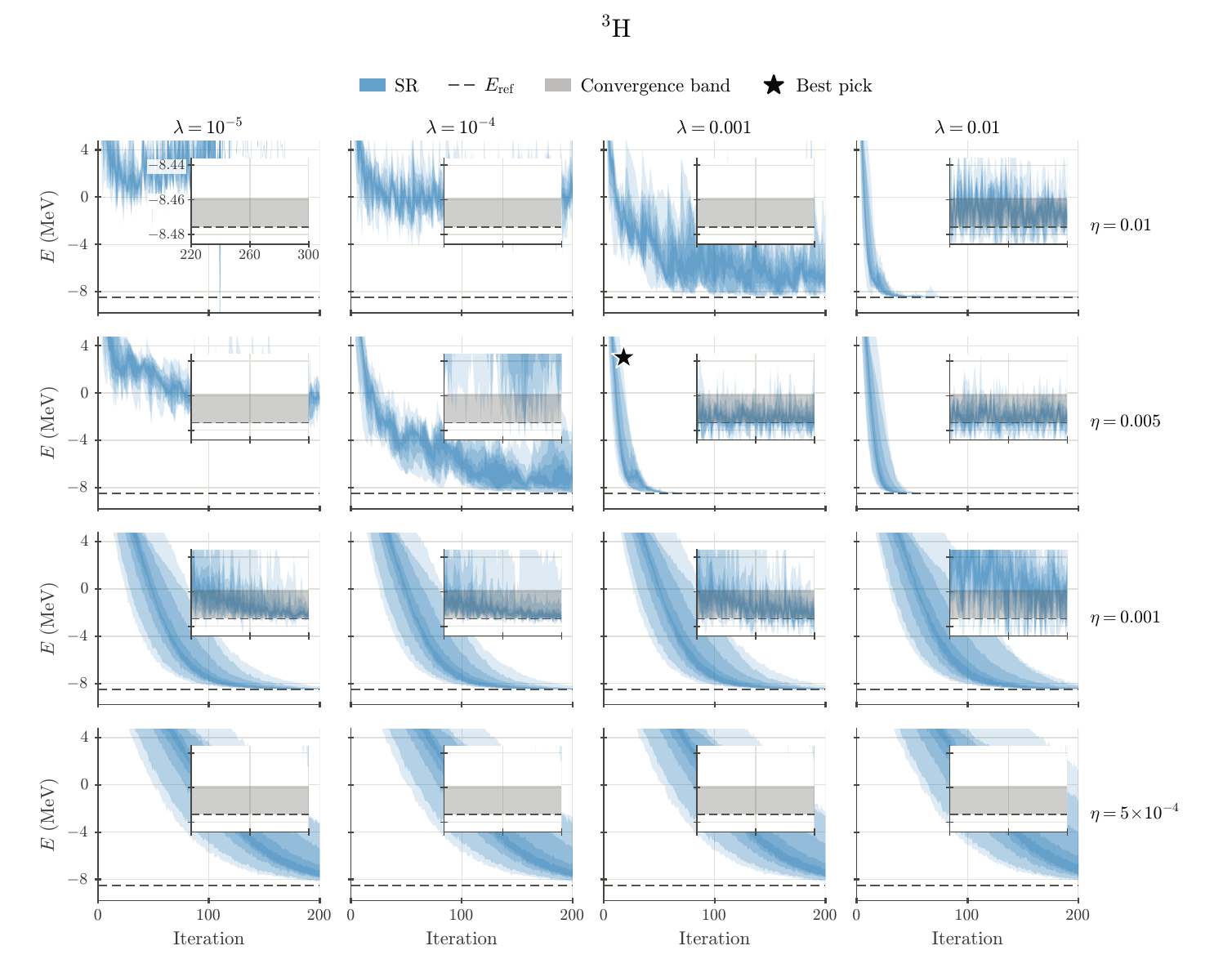}
    \caption{Same as Fig.~\ref{fig:tile-grids-nuclei-dgd-triton}, but for SR, with hyperparameter settings $(\eta,\lambda)$.}
    \label{fig:tile-grids-nuclei-sr-triton}
\vspace{2\baselineskip}
\makeatletter\def\@captype{table}\makeatother  
\caption{\label{tab:scores-triton-sr-w05} Same as Table~\ref{tab:scores-J2-01-dgd-w05}. The scores correspond to the hyperparameter settings of Fig.~\ref{fig:tile-grids-nuclei-sr-triton}.}
\begin{ruledtabular}
\begin{tabular}{l@{\hspace{1.2em}}ccc@{\hspace{1.2em}}ccc@{\hspace{1.2em}}ccc@{\hspace{1.2em}}ccc}
 & \multicolumn{3}{c}{$\lambda = 10^{-5}$} & \multicolumn{3}{c}{$\lambda = 10^{-4}$} & \multicolumn{3}{c}{$\lambda = 0.001$} & \multicolumn{3}{c}{$\lambda = 0.01$} \\
\cline{2-4}\cline{5-7}\cline{8-10}\cline{11-13}
$\eta$ & $\mathcal{Q}$ & $\mathcal{S}$ & $\mathcal{P}$ & $\mathcal{Q}$ & $\mathcal{S}$ & $\mathcal{P}$ & $\mathcal{Q}$ & $\mathcal{S}$ & $\mathcal{P}$ & $\mathcal{Q}$ & $\mathcal{S}$ & $\mathcal{P}$ \\
\hline
$0.01$ & 0.00 & 0.00 & 0.00 & 0.00 & 0.00 & 0.00 & 0.00 & 0.00 & 0.00 & 0.00 & 0.00 & 0.00 \\
$0.005$ & 0.00 & 0.00 & 0.00 & 0.00 & 0.00 & 0.00 & \textbf{1.00} & \textbf{0.58} & \textbf{0.79} & 0.90 & 0.65 & 0.77 \\
$0.001$ & 0.50 & 0.38 & 0.44 & 0.70 & 0.38 & 0.54 & 0.40 & 0.39 & 0.39 & 0.00 & 0.00 & 0.00 \\
$5\!\times\!10^{-4}$ & 0.00 & 0.00 & 0.00 & 0.00 & 0.00 & 0.00 & 0.00 & 0.00 & 0.00 & 0.00 & 0.00 & 0.00 \\
\end{tabular}
\end{ruledtabular}

\end{figure*}

\begin{figure*}[p]
    \includegraphics[width=\linewidth]{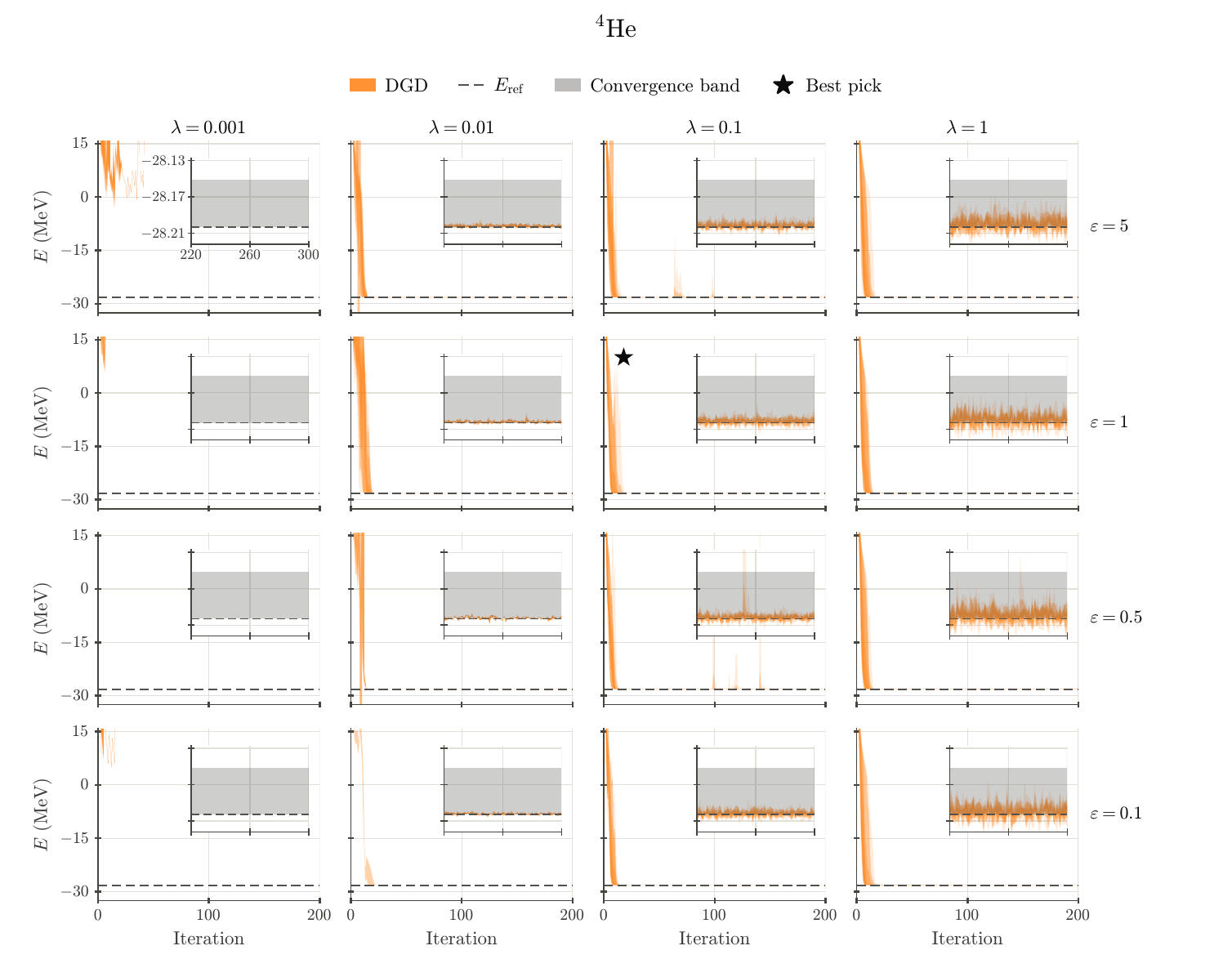}
    \caption{Energy minimization curves obtained with DGD for $^4$He, with hyperparameter settings $(\varepsilon,\lambda)$. Here, $E_\text{ref}=-28.20$ MeV, and is set by SR.}
    \label{fig:tile-grids-nuclei-dgd-helium}
\vspace{2\baselineskip}
\makeatletter\def\@captype{table}\makeatother  
\caption{\label{tab:scores-helium4-dgd-w05} Same as Table~\ref{tab:scores-J2-01-dgd-w05}. The scores correspond to the hyperparameter settings of Fig.~\ref{fig:tile-grids-nuclei-dgd-helium}.}
\begin{ruledtabular}
\begin{tabular}{l@{\hspace{1.2em}}ccc@{\hspace{1.2em}}ccc@{\hspace{1.2em}}ccc@{\hspace{1.2em}}ccc}
 & \multicolumn{3}{c}{$\lambda = 0.001$} & \multicolumn{3}{c}{$\lambda = 0.01$} & \multicolumn{3}{c}{$\lambda = 0.1$} & \multicolumn{3}{c}{$\lambda = 1$} \\
\cline{2-4}\cline{5-7}\cline{8-10}\cline{11-13}
$\varepsilon$ & $\mathcal{Q}$ & $\mathcal{S}$ & $\mathcal{P}$ & $\mathcal{Q}$ & $\mathcal{S}$ & $\mathcal{P}$ & $\mathcal{Q}$ & $\mathcal{S}$ & $\mathcal{P}$ & $\mathcal{Q}$ & $\mathcal{S}$ & $\mathcal{P}$ \\
\hline
$5$ & 0.00 & 0.00 & 0.00 & 0.60 & 0.96 & 0.78 & 0.90 & 0.96 & 0.93 & 1.00 & 0.96 & 0.98 \\
$1$ & 0.00 & 0.00 & 0.00 & 0.40 & 0.95 & 0.68 & \textbf{1.00} & \textbf{0.97} & \textbf{0.98} & 1.00 & 0.96 & 0.98 \\
$0.5$ & 0.00 & 0.00 & 0.00 & 0.20 & 0.96 & 0.58 & 1.00 & 0.93 & 0.96 & 1.00 & 0.96 & 0.98 \\
$0.1$ & 0.00 & 0.00 & 0.00 & 0.30 & 0.94 & 0.62 & 1.00 & 0.97 & 0.98 & 1.00 & 0.96 & 0.98 \\
\end{tabular}
\end{ruledtabular}

\end{figure*}

\begin{figure*}[p]
    \includegraphics[width=\linewidth]{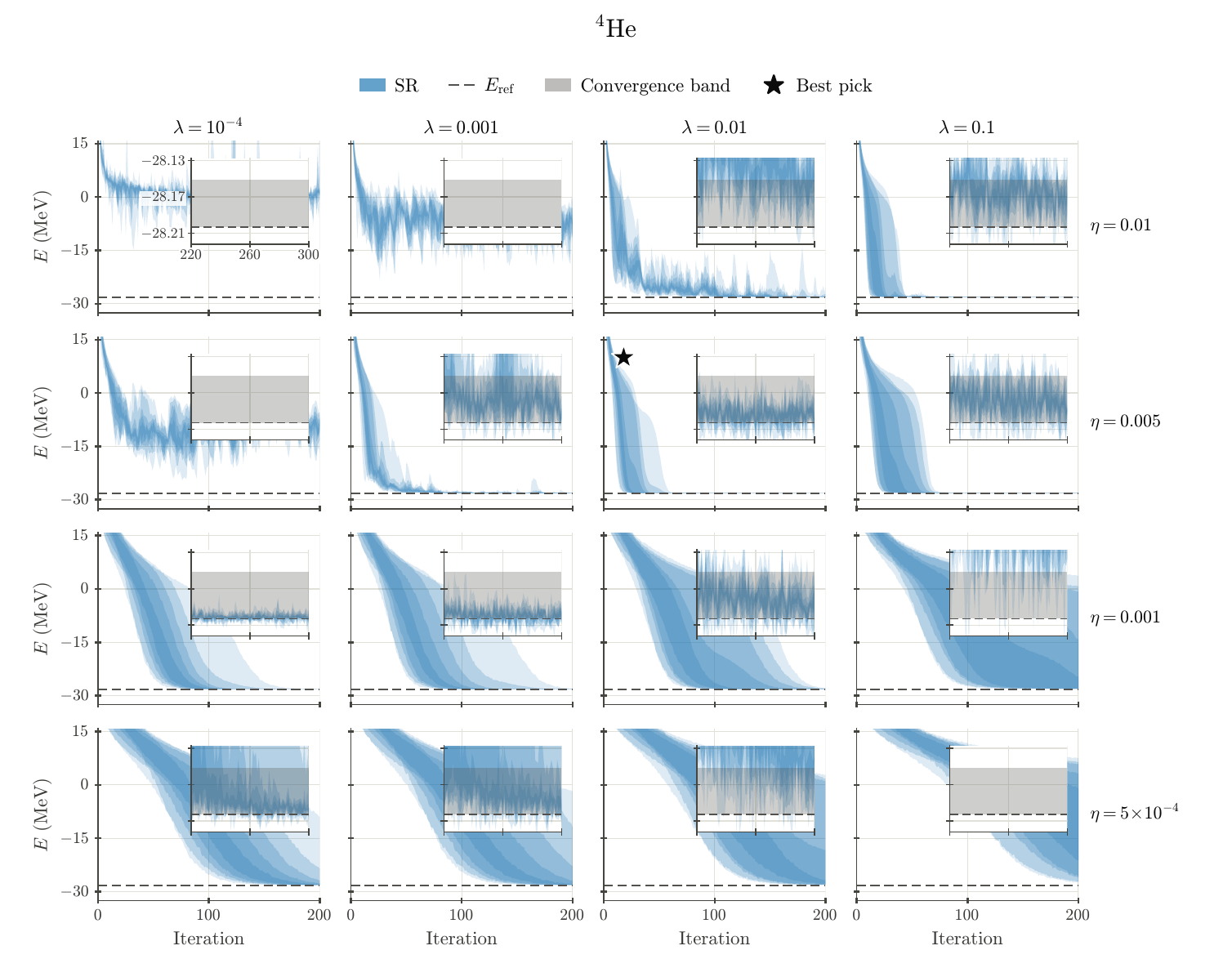}
    \caption{Same as Fig.~\ref{fig:tile-grids-nuclei-dgd-helium}, but for SR, with hyperparameter settings $(\eta,\lambda)$.}
    \label{fig:tile-grids-nuclei-sr-helium}
\vspace{2\baselineskip}
\makeatletter\def\@captype{table}\makeatother  
\caption{\label{tab:scores-helium4-sr-w05} Same as Table~\ref{tab:scores-J2-01-dgd-w05}. The scores correspond to the hyperparameter settings of Fig.~\ref{fig:tile-grids-nuclei-sr-helium}.}
\begin{ruledtabular}
\begin{tabular}{l@{\hspace{1.2em}}ccc@{\hspace{1.2em}}ccc@{\hspace{1.2em}}ccc@{\hspace{1.2em}}ccc}
 & \multicolumn{3}{c}{$\lambda = 10^{-4}$} & \multicolumn{3}{c}{$\lambda = 0.001$} & \multicolumn{3}{c}{$\lambda = 0.01$} & \multicolumn{3}{c}{$\lambda = 0.1$} \\
\cline{2-4}\cline{5-7}\cline{8-10}\cline{11-13}
$\eta$ & $\mathcal{Q}$ & $\mathcal{S}$ & $\mathcal{P}$ & $\mathcal{Q}$ & $\mathcal{S}$ & $\mathcal{P}$ & $\mathcal{Q}$ & $\mathcal{S}$ & $\mathcal{P}$ & $\mathcal{Q}$ & $\mathcal{S}$ & $\mathcal{P}$ \\
\hline
$0.01$ & 0.00 & 0.00 & 0.00 & 0.00 & 0.00 & 0.00 & 0.00 & 0.00 & 0.00 & 0.00 & 0.00 & 0.00 \\
$0.005$ & 0.00 & 0.00 & 0.00 & 0.50 & 0.43 & 0.46 & \textbf{1.00} & \textbf{0.84} & \textbf{0.92} & 0.40 & 0.45 & 0.42 \\
$0.001$ & 1.00 & 0.63 & 0.81 & 1.00 & 0.61 & 0.80 & 0.60 & 0.47 & 0.54 & 0.00 & 0.00 & 0.00 \\
$5\!\times\!10^{-4}$ & 0.60 & 0.37 & 0.49 & 0.60 & 0.35 & 0.48 & 0.00 & 0.00 & 0.00 & 0.00 & 0.00 & 0.00 \\
\end{tabular}
\end{ruledtabular}

\end{figure*}

\begin{figure*}[p]
    \includegraphics[width=\linewidth]{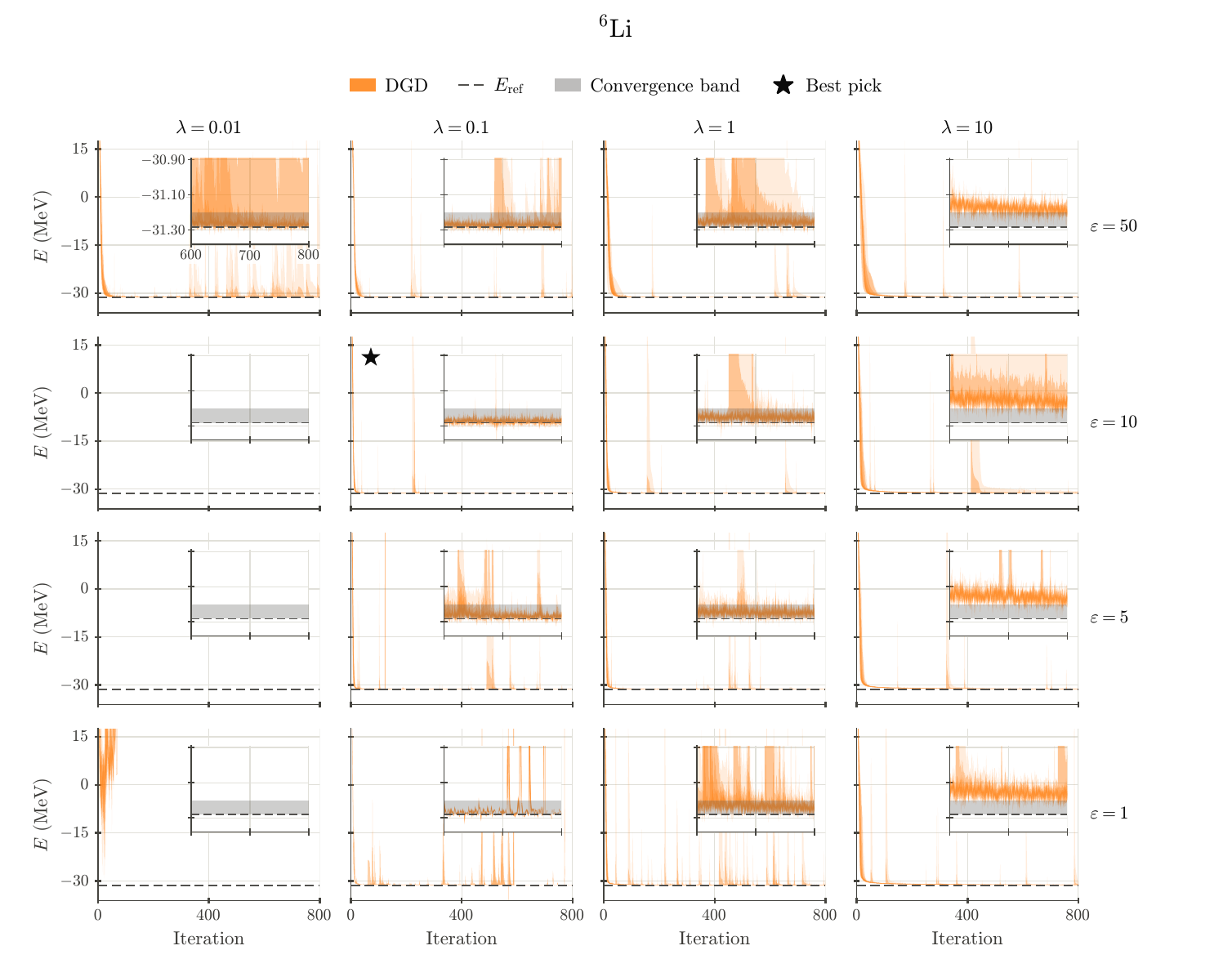}
    \caption{Energy minimization curves obtained with DGD for $^6$Li, with hyperparameter settings $(\varepsilon,\lambda)$. Here, $E_\text{ref}=-31.28$ MeV, and is set by DGD.}
    \label{fig:tile-grids-nuclei-dgd-lithium}
\vspace{2\baselineskip}
\makeatletter\def\@captype{table}\makeatother  
\caption{\label{tab:scores-lithium6-dgd-w05} Same as Table~\ref{tab:scores-J2-01-dgd-w05}. The scores correspond to the hyperparameter settings of Fig.~\ref{fig:tile-grids-nuclei-dgd-lithium}.}
\begin{ruledtabular}
\begin{tabular}{l@{\hspace{1.2em}}ccc@{\hspace{1.2em}}ccc@{\hspace{1.2em}}ccc@{\hspace{1.2em}}ccc}
 & \multicolumn{3}{c}{$\lambda = 0.01$} & \multicolumn{3}{c}{$\lambda = 0.1$} & \multicolumn{3}{c}{$\lambda = 1$} & \multicolumn{3}{c}{$\lambda = 10$} \\
\cline{2-4}\cline{5-7}\cline{8-10}\cline{11-13}
$\varepsilon$ & $\mathcal{Q}$ & $\mathcal{S}$ & $\mathcal{P}$ & $\mathcal{Q}$ & $\mathcal{S}$ & $\mathcal{P}$ & $\mathcal{Q}$ & $\mathcal{S}$ & $\mathcal{P}$ & $\mathcal{Q}$ & $\mathcal{S}$ & $\mathcal{P}$ \\
\hline
$50$ & 0.70 & 0.84 & 0.77 & 0.80 & 0.91 & 0.86 & 0.60 & 0.87 & 0.73 & 0.00 & 0.00 & 0.00 \\
$10$ & 0.10 & 0.44 & 0.27 & \textbf{1.00} & \textbf{0.89} & \textbf{0.94} & 0.80 & 0.73 & 0.77 & 0.00 & 0.00 & 0.00 \\
$5$ & 0.00 & 0.00 & 0.00 & 0.80 & 0.86 & 0.83 & 0.60 & 0.72 & 0.66 & 0.00 & 0.00 & 0.00 \\
$1$ & 0.00 & 0.00 & 0.00 & 0.10 & 0.47 & 0.29 & 0.30 & 0.51 & 0.40 & 0.00 & 0.00 & 0.00 \\
\end{tabular}
\end{ruledtabular}

\end{figure*}

\begin{figure*}[p]
    \includegraphics[width=\linewidth]{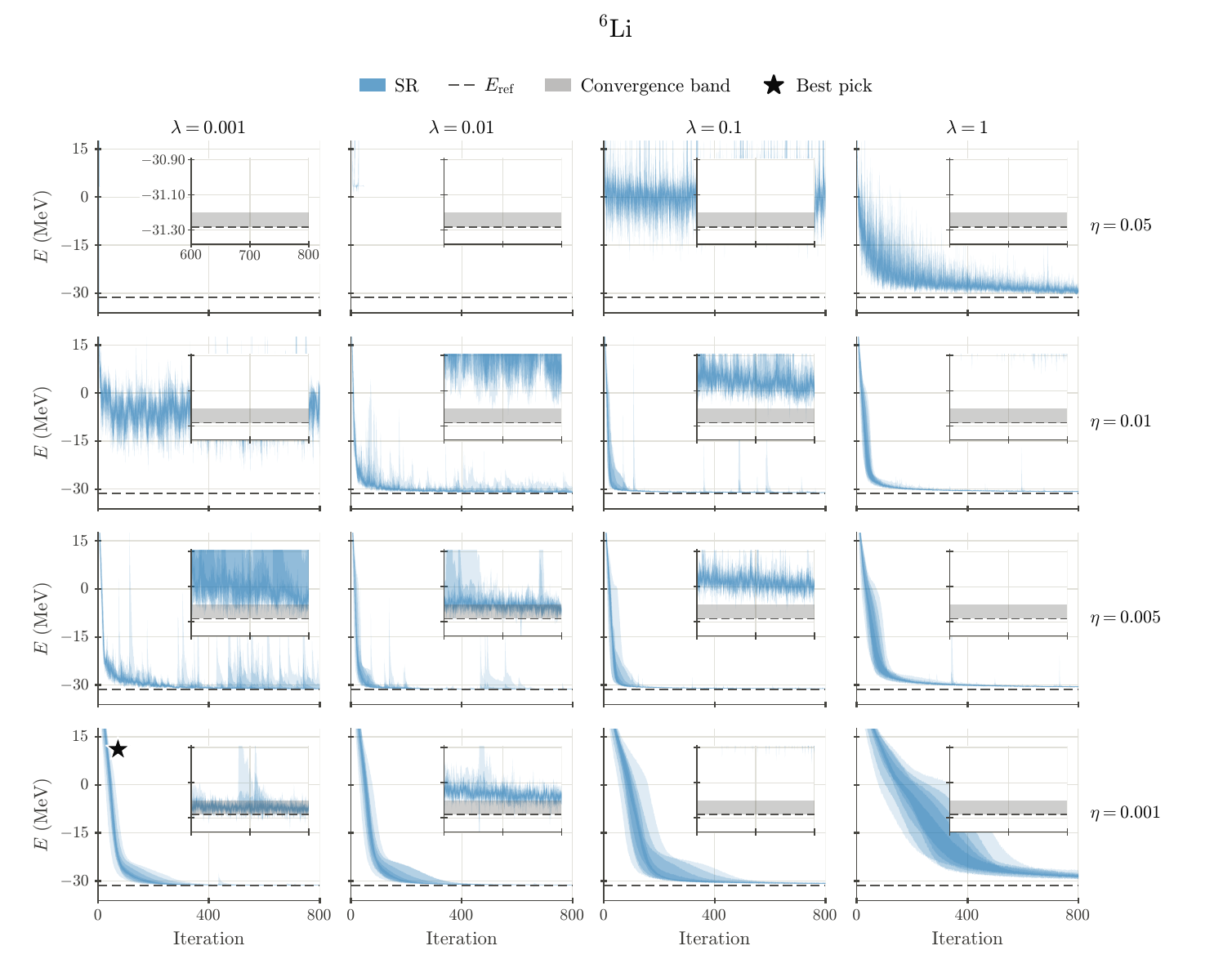}
    \caption{Same as Fig.~\ref{fig:tile-grids-nuclei-dgd-lithium}, but for SR, with hyperparameter settings $(\eta,\lambda)$.}
    \label{fig:tile-grids-nuclei-sr-lithium}
\vspace{2\baselineskip}
\makeatletter\def\@captype{table}\makeatother  
\caption{\label{tab:scores-lithium6-sr-w05} Same as Table~\ref{tab:scores-J2-01-dgd-w05}. The scores correspond to the hyperparameter settings of Fig.~\ref{fig:tile-grids-nuclei-sr-lithium}.}
\begin{ruledtabular}
\begin{tabular}{l@{\hspace{1.2em}}ccc@{\hspace{1.2em}}ccc@{\hspace{1.2em}}ccc@{\hspace{1.2em}}ccc}
 & \multicolumn{3}{c}{$\lambda = 0.001$} & \multicolumn{3}{c}{$\lambda = 0.01$} & \multicolumn{3}{c}{$\lambda = 0.1$} & \multicolumn{3}{c}{$\lambda = 1$} \\
\cline{2-4}\cline{5-7}\cline{8-10}\cline{11-13}
$\eta$ & $\mathcal{Q}$ & $\mathcal{S}$ & $\mathcal{P}$ & $\mathcal{Q}$ & $\mathcal{S}$ & $\mathcal{P}$ & $\mathcal{Q}$ & $\mathcal{S}$ & $\mathcal{P}$ & $\mathcal{Q}$ & $\mathcal{S}$ & $\mathcal{P}$ \\
\hline
$0.05$ & 0.00 & 0.00 & 0.00 & 0.00 & 0.00 & 0.00 & 0.00 & 0.00 & 0.00 & 0.00 & 0.00 & 0.00 \\
$0.01$ & 0.00 & 0.00 & 0.00 & 0.00 & 0.00 & 0.00 & 0.00 & 0.00 & 0.00 & 0.00 & 0.00 & 0.00 \\
$0.005$ & 0.00 & 0.00 & 0.00 & 0.00 & 0.00 & 0.00 & 0.00 & 0.00 & 0.00 & 0.00 & 0.00 & 0.00 \\
$0.001$ & \textbf{0.60} & \textbf{0.53} & \textbf{0.57} & 0.00 & 0.00 & 0.00 & 0.00 & 0.00 & 0.00 & 0.00 & 0.00 & 0.00 \\
\end{tabular}
\end{ruledtabular}

\end{figure*}

For completeness, we now show the energy minimization curves obtained for a relevant subset of the explored hyperparameter settings, both for spin systems and nuclei. For clarity,
we separate the plots for DGD (even numbered figures) and SR (odd numbered figures). 
We display in each of the Figs.~\ref{fig:tile-grids-spins-dgd-j2-0.1}--\ref{fig:tile-grids-nuclei-sr-lithium} a $4\times 4$ grid of panels
with $10$ minimization curves for a given hyperparameter setting. For DGD, we recall that
the hyperparameters are $(\varepsilon,\lambda)$ and for SR, $(\eta,\lambda)$.
The panels marked with a star correspond to the setting chosen automatically by the criterion
detailed in Sec.~\ref{app:best-selection-criteria} with weight $w=0.5$.
The insets show the last iterations.
Note that these do not necessarily correspond to the iterations shown in the main panels,
whose ranges have been cut for clarity.

Results on spin systems are represented in
Figs.~\ref{fig:tile-grids-spins-dgd-j2-0.1}--\ref{fig:tile-grids-spins-sr-j2-0.9}
while nuclei are in Figs.~\ref{fig:tile-grids-nuclei-dgd-deuteron}--\ref{fig:tile-grids-nuclei-sr-lithium}.
To facilitate the comparison between DGD and SR plots, the scale of the main axes and of the insets has been kept 
fixed for the same physical system i.e.\ for the same $J_2$ value or isotope.
Below each figure, we include a table with the performance score~(\ref{eq:performance}) of every setting
shown in the figure, decomposed in terms of its speed score $\mathcal S$ and its quality score $\mathcal Q$,
for reference. The setting with the highest overall performance $\mathcal P$ is highlighted in boldface.

Globally, we observe as expected that increasing $\lambda$ provides more stability at the cost of a slower convergence.
If decreased too much, severe instabilities appear preventing convergence from being reached.
At fixed $\lambda$, we also reproduce the general trend that lowering $\eta$ for SR
stabilizes the minimization at the cost of speed. For DGD, we observe a milder effect where
increasing $\varepsilon$ improves the stability with only a slight reduction of speed.
This supports our \emph{a priori} estimation to take $\varepsilon$ as small as possible
in order to keep the penalty close to $E(\theta+\delta)$.

We note that DGD is more resilient to hyperparameter changes.
This can be seen in Figs.~\ref{fig:tile-grids-spins-dgd-j2-0.1} and~\ref{fig:tile-grids-spins-sr-j2-0.1}
and their corresponding tables.
There, $69\%$ of the settings show a quality score above $0.9$ for DGD,
while only $31\%$ of the settings have $\mathcal Q\geq 0.9$ for SR.
This trend holds across all spin systems, for which on average, $43\%$ of the settings have $\mathcal Q\geq 0.9$ for DGD,
and only $11\%$ for SR. For nuclear systems, we reach $52\%$ for DGD against $20\%$ for SR.

Among settings with $\mathcal Q\geq 0.5$,
i.e.\ with more than half of the runs converging,
DGD converges, on average, in fewer iterations than SR.
In spin systems, the average speed score of DGD among those systems
is $0.68$, against $0.62$ for SR.
For nuclei, it reaches $0.94$ for DGD and $0.57$ for SR,
illustrating further the more pronounced speed-up for nuclear systems that we report in the Letter.
This supports our hypothesis that DGD is more advantageous
for systems with complex interactions, as the Hamiltonian geometry plays a bigger role.

In a few cases, the selected hyperparameter setting generates some runs with oscillatory behavior
during the first iterations while neighboring panels show smoother minimizations.
These can be explained by the fact that, by being at the
edge of stability, the few oscillating runs present a better overall convergence in their tails,
as shown in the insets, which is what our selection criterion mainly rewards.
This is the case, for instance, of Fig.~\ref{fig:tile-grids-spins-sr-j2-0.5}, where the picked setting
$(\eta,\lambda)=(0.01,0.001)$ shows large oscillations for some of its runs, while its neighbor
$(\eta,\lambda)=(0.01,0.01)$ behaves smoothly. Looking at the inset, we see that none of the runs
of the smoother setting have converged yet.
Furthermore, note that the runs of the selected settings need to have suppressed their oscillations rather quickly,
to avoid their speed score $\mathcal S(s)$ to vanish.
Therefore, even if rapid oscillatory behaviors can be observed in the initial phase of the minimization,
a setting can still be chosen if for most of its runs the oscillations are rapidly suppressed
and converge to the energy minimum accurately.

\bibliographystyle{apsrev4-2}
\bibliography{biblio}